\pdfoutput=1
\documentclass{article}
\usepackage{arxiv}
\usepackage[numbers,sort&compress]{natbib}
\usepackage[utf8]{inputenc}
\usepackage[T1]{fontenc}
\usepackage{lmodern}
\usepackage[expansion=false]{microtype}
\usepackage{amsmath,amssymb,amsthm}
\usepackage{array}
\usepackage{booktabs}
\usepackage{graphicx}
\usepackage{xcolor}
\usepackage{caption}
\usepackage{enumitem}
\usepackage{placeins}
\usepackage[hyphens]{url}
\usepackage{hyperref}
\hypersetup{linkcolor=blue!60!black,citecolor=blue!60!black,urlcolor=blue!60!black}
\newcommand{\doi}[1]{\href{https://doi.org/#1}{\path{#1}}}

\definecolor{terracotta}{HTML}{C2410C}
\definecolor{draftblue}{HTML}{0369A1}

\newcommand{\Nat}{\mathbb{N}}
\newcommand{\Int}{\mathbb{Z}}
\newcommand{\lmder}[1]{\overset{#1}{\Longrightarrow}_{\mathrm{lm}}}
\newcommand{\der}[1]{\overset{#1}{\Longrightarrow}}
\newcommand{\run}[3]{#1\overset{#2}{\rightsquigarrow}#3}
\newcommand{\nt}{\mathrm{nt}}
\newcommand{\llbracket}{[\![}
\newcommand{\rrbracket}{]\!]}
\newcommand{\Szlm}{\mathrm{Sz}_{\mathrm{lm}}}
\newcommand{\Glm}{G_{\mathrm{lm}}}
\newcommand{\Llm}{L_{\mathrm{lm}}}

\newcommand{\PNlm}[1]{\mathbf{PN}^{\mathrm{lm}}_{#1}}
\newcommand{\PNlml}[1]{\mathbf{PN}^{\mathrm{lm},\lambda}_{#1}}
\newcommand{\U}{U_k}

\theoremstyle{plain}
\newtheorem{theorem}{Theorem}[section]
\newtheorem{lemma}[theorem]{Lemma}
\newtheorem{proposition}[theorem]{Proposition}
\newtheorem{corollary}[theorem]{Corollary}
\theoremstyle{definition}
\newtheorem{definition}[theorem]{Definition}
\newtheorem{example}[theorem]{Example}
\theoremstyle{remark}
\newtheorem{remark}[theorem]{Remark}

\hypersetup{pdftitle={Petri Net Controlled Grammars Revisited: Decidability, Complexity, and Pushdown Vector Addition Systems},pdfauthor={Sherzod Turaev, Nor Haniza Sarmin, Wan Heng Fong}}

\title{Petri Net Controlled Grammars Revisited: Decidability, Complexity, and Pushdown Vector Addition Systems}

\author{
  Sherzod Turaev\thanks{Corresponding author. ORCID: 0000-0001-6661-8469.} \\
  Department of Computer Science and Software Engineering \\
  College of Computing and Artificial Intelligence \\
  United Arab Emirates University \\
  Al Ain, United Arab Emirates \\
  \texttt{sherzod@uaeu.ac.ae} \\
  \And
  Nor Haniza Sarmin\thanks{ORCID: 0000-0003-4291-5746.} \\
  Department of Mathematical Sciences, Faculty of Science \\
  Universiti Teknologi Malaysia, Johor Bahru, Malaysia \\
  Department of Mathematics, Faculty of Science and Technology \\
  Universitas Airlangga, Surabaya, Indonesia \\
  \texttt{nhs@utm.my} \\
  \And
  Wan Heng Fong\thanks{ORCID: 0000-0001-8202-4388.} \\
  Department of Mathematical Sciences, Faculty of Science \\
  Universiti Teknologi Malaysia \\
  Johor Bahru, Malaysia \\
  \texttt{fwh@utm.my} \\
}
\date{}

\begin{document}

\maketitle

\begin{abstract}
Petri net controlled grammars regulate the derivations of a context-free grammar by a Petri net whose transitions are labeled by the rules. Control by $k$-Petri nets, the context-free Petri net of the grammar extended by $k$ places, gives one of their best studied hierarchies. Their membership and emptiness problems are decidable, but, apart from parsing algorithms for subclasses, no complexity bounds are known, and the leftmost mode has not been considered. We prove that emptiness for leftmost $k$-Petri net controlled grammars and reachability for $k$-dimensional pushdown vector addition systems are polynomial-time interreducible, with places corresponding exactly to dimensions. Hence leftmost emptiness is decidable for every $k$, Ackermann-hard when $k$ is part of the input, and $\mathcal{F}_d$-hard for $\lfloor d/2\rfloor+6$ places, for every $d\geq3$, even without erasing rules. For grammars without erasing and cyclic rules, leftmost membership is polynomial for every fixed $k$, whereas unrestricted membership is only known to be in NP, and both are NP-complete when $k$ is part of the input. We prove unrestricted emptiness Ackermann-complete, so leftmost emptiness is at least as hard with $k$ in the input, and characterize the leftmost families with erasing rules by pushdown automata with $k$ partially blind counters.
\end{abstract}


\section{Introduction}\label{sec:intro}

It is well known that context-free grammars cannot describe all phenomena of natural and programming languages, and that their extension to context-sensitive grammars, though powerful enough, gives up almost every decision procedure that makes the context-free case useful. Grammars with regulated rewriting were introduced to overcome this tension: a context-free grammar is kept as the generating device, and an additional mechanism selects which of its derivations are admitted, so that the generative power grows while a part of the good properties of the context-free languages survives \citep{dassowpaun1989}. Petri net controlled grammars, introduced by Dassow and Turaev, belong to this family and use a Petri net as the selecting device \citep{dassow2008kpn,dassow2009labeling,turaev2010thesis}. Their starting point is the observation that a context-free grammar and its derivations are themselves a Petri net in disguise, its \emph{context-free Petri net}, in which the places are the nonterminals, the transitions are the rules, and the tokens are the occurrences of nonterminals in a sentential form; a derivation is admitted if its sequence of rules is an occurrence sequence of a control net that is built on top of this net. The original motivation came from systems biology, where the grammar describes the biochemical transformations of a metabolic pathway and the net its concurrent structure \citep{turaev2010thesis}. With arbitrary nets and final markings, these grammars are equivalent to matrix grammars without appearance checking \citep{dassow2009labeling,zetzsche2011erasing}, and \citet{zetzsche2011erasing} showed that erasing rules can be eliminated from them, which recasts the open question whether erasing rules add power to matrix grammars; adding $k$ places to the context-free Petri net yields the families $\mathbf{PN}_k$, which form an infinite hierarchy inside the matrix languages \citep{dassow2008kpn,dassow2010bounded}; control by special classes of nets yields a further hierarchy between the context-free and the matrix languages \citep{dassow2009special}; and variants with place capacities \citep{selamat2010capacities,stiebe2010capacity}, with place-labeled nets \citep{jan2015aip,jan2017scienceasia}, with concurrent firing of transitions \citep{mavlankulov2018kyb} and other extensions of the control net followed, an account of which is given by \citet{dassow2012chapter}.

The decision problems of this line were settled early and, as it seemed, completely. Membership and emptiness reduce to the reachability problem for Petri nets, whose decidability makes them decidable, in the spirit of \citet{hack1976} for Petri net languages and of \citet{hauschildt1994} for matrix grammars, and \citet{nishida2012tcs,nishida2012la} gave Earley-style parsing algorithms for grammars without erasing and cyclic rules, including an algorithm that is polynomial in the length of the word for a subclass of $k$-Petri net controlled grammars. However, beyond these parsing results no complexity bounds have been stated for Petri net controlled grammars, and in the meantime the complexity of reachability itself has been determined: it is not elementary \citep{czerwinski2021jacm} and, in fact, Ackermann-complete \citep{czerwinski2021ack,leroux2021,leroux2019}. A second gap is less visible but, as we shall see, more consequential. Leftmost derivations have a long and instructive history in regulated rewriting, from the collapse of regularly controlled grammars to the context-free languages under the leftmost restriction \citep{ginsburg1968} to the twelve leftmost modes of matrix grammars, most of which characterize the recursively enumerable languages \citep{salomaa1972,dfp1999,fernau2000}. Though the control net of a Petri net controlled grammar observes nothing but the sequence of applied rules, which makes the leftmost restriction particularly natural for it, the leftmost mode has not yet been studied for these grammars.

Under the leftmost restriction, the sequences of rules of the terminal derivations of a context-free grammar form its left Szilard language, which is a very simple deterministic context-free language \citep{makinen1984}, whereas the unrestricted sequences form a Petri net language \citep{crespi1977}. The emptiness problem for a leftmost Petri net controlled grammar therefore asks whether a context-free language meets a Petri net language, and this is the reachability problem for pushdown vector addition systems, or, in the equivalent formulation of \citet{lst2015}, for grammar-controlled vector addition systems (GVAS). In the verification community, where it models recursive programs that manipulate unbounded counters, this problem has been one of the central open questions for more than a decade. \citet{atig2011} solved it for context-free languages of finite index, \citet{biziere2025} solved the one-dimensional case, and \citet{guttenberg2026} have now shown that it is decidable in general, while \citet{czerwinski2023} proved dimension-parametric lower bounds that are stronger than those for plain vector addition systems. The two lines of research have nevertheless developed largely independently. The closest connection is algebraic: in the valence framework of \citet{zetzsche2011monoids,zetzsche2013silent}, Petri net controlled grammars are valence grammars over powers of the bicyclic monoid, and automata whose storage combines a pushdown with partially blind counters are among the storage types studied there. What has not been observed is that, under the leftmost restriction, the decision problems of Petri net controlled grammars are exactly reachability problems for pushdown or grammar-controlled vector addition systems. To overcome this gap, we revisit Petri net controlled grammars through their decision problems and their leftmost mode.

In the current research, we study leftmost $k$-Petri net controlled grammars, compare them with the unrestricted mode, and make the following main contributions.
\begin{enumerate}[leftmargin=*]
\item We prove a bridge theorem (Theorem~\ref{thm:bridge}): emptiness for leftmost $k$-Petri net controlled grammars and reachability for $k$-dimensional grammar-controlled vector addition systems (GVAS), the grammar-based form of pushdown vector addition systems, are polynomial-time interreducible, the number of additional places corresponding exactly to the dimension, and the problem is equally hard for grammars without erasing rules. Since GVAS and pushdown vector addition systems translate into each other with the dimension preserved (Lemma~\ref{lem:pvass}), the theorem holds for both.
\item We derive the consequences for emptiness (Section~\ref{sec:consequences}): decidability for every number of places, Ackermann-hardness when this number is part of the input, $\mathcal{F}_d$-hardness for $\lfloor d/2\rfloor+6$ places for every $d\geq3$, and an independent decision procedure, with an explicit index bound, for grammars in which no nonterminal derives two copies of itself.
\item We determine the complexity of membership (Section~\ref{sec:membership}): for grammars without erasing and cyclic rules it is solvable in polynomial time for every fixed number of places, it is NP-complete when the number of places is part of the input, already for right-linear grammars over a one-letter alphabet, and with erasing rules it is exactly as hard as emptiness.
\item We compare the two modes (Section~\ref{sec:table}): when the number of places is part of the input, emptiness in the unrestricted mode is Ackermann-complete, and so is membership with cycles of unit rules, in both modes; the comparison, collected in Table~\ref{tab:landscape}, shows that, for grammars without erasing and cyclic rules and a fixed number of places, membership is polynomial in the leftmost mode and only known to be in NP in the unrestricted mode, while for emptiness, with the number of places part of the input, it is at least as hard as the unrestricted mode.
\item We characterize the generative power of the leftmost mode (Section~\ref{sec:power}): the leftmost $k$-place families with erasing rules coincide with the languages of pushdown automata with $k$ partially blind counters, which is the leftmost instance of the correspondence between valence grammars and valence automata and yields their closure properties, and without erasing and cyclic rules the leftmost languages are context-sensitive.
\end{enumerate}
Of these results, the decidability of leftmost emptiness and its lower bounds are inherited, through the bridge theorem, from the results on pushdown vector addition systems cited above; what is new there is the bridge itself, which preserves the dimension in both directions and holds for grammars without erasing rules, whereas the results on membership, on the unrestricted mode and on generative power are proved directly. The open problems that these results leave are discussed in the conclusion; several of them are, through the bridge theorem, questions about pushdown vector addition systems stated in the language of regulated rewriting.

The paper is organized as follows. Section~\ref{sec:prelim} recalls leftmost derivations, the left Szilard grammar, Petri nets, $k$-Petri net controlled grammars and grammar-controlled vector addition systems, and relates the latter to pushdown vector addition systems. Section~\ref{sec:leftmost} introduces the leftmost mode and isolates the contribution of the counters. Section~\ref{sec:bridge} proves the bridge theorem, and Section~\ref{sec:consequences} draws its consequences for emptiness. Section~\ref{sec:membership} is devoted to membership, Section~\ref{sec:table} compares the leftmost and the unrestricted mode and collects the results in Table~\ref{tab:landscape}, and Section~\ref{sec:power} studies the generative power. Lastly, Section~\ref{sec:conclusion} concludes the paper and discusses the questions that remain open.

\section{Preliminaries}\label{sec:prelim}

We assume that the reader is familiar with the basic notions of formal language theory and of Petri nets, and we refer to \citet{turaev2010thesis} and \citet{dassow2010bounded} for the notions concerning Petri net controlled grammars that we use without further explanation. We write $\Nat$ for the set of nonnegative integers, $\Int$ for the set of integers, $\lambda$ for the empty word, and $|x|$ for the length of a word $x$; vectors of $\Int^k$ are compared componentwise, and $e_1,\ldots,e_k$ denote the unit vectors of $\Int^k$.

Decision problems are named as usual, so we speak of the \emph{emptiness problem} although the instances that our reductions map to each other are the positive ones, those with a nonempty language; every reduction in this paper preserves nonemptiness, and every complexity class that we use is closed under complement, so nothing depends on this convention. Nonelementary complexities are measured in the fast-growing hierarchy of \citet{schmitz2016}. For $k\geq3$, the class $\mathcal{F}_k$ consists of the problems decidable in time $F_k(p(n))$ on inputs of size $n$, where $F_k$ is the $k$th fast-growing function, $F_3$ being a tower of exponentials and $F_{k+1}$ an iteration of $F_k$, and $p$ ranges over the functions of the lower levels, which for $k=3$ are the elementary functions; $\mathcal{F}_k$-hardness is understood under reductions computable within these lower levels. The class $\mathcal{F}_\omega$ is defined in the same way from the Ackermann function $F_\omega$ with primitive recursive $p$, a problem is \emph{Ackermann-complete} if it belongs to $\mathcal{F}_\omega$ and every problem of $\mathcal{F}_\omega$ reduces to it by a primitive recursive reduction, and an algorithm is \emph{hyper-Ackermannian} if its running time is bounded by a function of the class $\mathcal{F}_{\omega^\omega}$.

\subsection{Leftmost derivations and the left Szilard grammar}

A \emph{context-free grammar} is a quadruple $G=(V,\Sigma,S,R)$, where $V$ and $\Sigma$ are disjoint alphabets of nonterminals and terminals, $S\in V$ is the start symbol, and $R$ is a finite set of rules $r: A\rightarrow\alpha$ with $A\in V$ and $\alpha\in(V\cup\Sigma)^*$, each rule carrying a unique label, so that we may identify a rule with its label and regard $R$ as an alphabet. A rule $A\rightarrow\lambda$ is an \emph{erasing rule} and a rule $A\rightarrow B$ with $B\in V$ is a \emph{unit rule}; the grammar is \emph{$\lambda$-free} if it has no erasing rule, and \emph{cycle-free} if there is no nonterminal $A$ with $A\der{}^{+}A$, the rules of such a derivation being called \emph{cyclic}, so that a grammar without cyclic rules is cycle-free. The \emph{size} of $G$ is $\sum_{A\rightarrow\alpha\in R}(1+|\alpha|)$, and the size of a $k$-Petri net controlled grammar or of a vector addition system is the length of its description with numbers written in binary. For $\pi=r_1r_2\cdots r_n\in R^*$ we write $x\der{\pi}y$ when $y$ is obtained from $x$ by applying $r_1,r_2,\ldots,r_n$ in this order, and $x\lmder{\pi}y$ when, in addition, every step rewrites the leftmost occurrence of a nonterminal in the current sentential form; such a derivation is called a \emph{leftmost derivation}. The \emph{left Szilard language} of $G$ is
\[
\Szlm(G)=\{\pi\in R^* \mid S\lmder{\pi}w \text{ for some } w\in\Sigma^*\}.
\]
We denote by $\nt:(V\cup\Sigma)^*\rightarrow V^*$ the morphism that erases terminals and keeps nonterminals.

\begin{definition}\label{def:Glm}
The \emph{left Szilard grammar} of $G=(V,\Sigma,S,R)$ is the context-free grammar $\Glm=(V,R,S,R_{\mathrm{lm}})$ whose terminal alphabet is the set of labels $R$ and whose rules are
\[
R_{\mathrm{lm}}=\{A\rightarrow r\,\nt(\alpha) \mid r: A\rightarrow\alpha\in R\}.
\]
\end{definition}

In $\Glm$ every terminal occurs in exactly one rule and is the first symbol of its right side, so $\Glm$ is a very simple grammar, and by Lemma~\ref{lem:Szlm} below left Szilard languages are very simple deterministic context-free languages; the relationship between context-free languages and Szilard languages is studied by \citet{makinen1984}. We need the correspondence in the form of the following two lemmas, which make explicit that the rule sequence of a leftmost derivation is the preorder traversal of its derivation tree.

\begin{lemma}\label{lem:decomp}
Let $x_0,\ldots,x_m\in\Sigma^*$ and $B_1,\ldots,B_m\in V$, and let $\pi\in R^*$ and $w\in\Sigma^*$. Then 
$x_0B_1x_1\cdots B_mx_m\lmder{\pi}w$
if and only if $\pi=\pi_1\pi_2\cdots\pi_m$ and $w=x_0w_1x_1\cdots w_mx_m$ for some $\pi_j\in R^*$ and $w_j\in\Sigma^*$ with $B_j\lmder{\pi_j}w_j$ for $1\leq j\leq m$.
\end{lemma}

\begin{proof}
For the \emph{if} part, we apply $\pi_1$ to the occurrence of $B_1$; since $x_0$ consists of terminals, the leftmost nonterminal of each intermediate sentential form $x_0\beta x_1B_2\cdots B_mx_m$ is the leftmost nonterminal of $\beta$ as long as $\beta$ contains one, so the steps are leftmost, and once $\beta=w_1$ we continue with $\pi_2$ on $B_2$ in the same way. For the \emph{only if} part, we use the fact that in any derivation from $x_0B_1x_1\cdots B_mx_m$ every rewritten occurrence of a nonterminal descends from exactly one of the occurrences $B_1,\ldots,B_m$. If a step of a leftmost derivation rewrites a descendant of $B_j$, then all descendants of $B_1,\ldots,B_{j-1}$ are terminal at that moment, since otherwise a nonterminal would stand to the left of the rewritten one. Hence all steps on descendants of $B_1$ precede all steps on descendants of $B_2$, and so on, and the steps on descendants of $B_j$ form, in their order, a leftmost derivation $B_j\lmder{\pi_j}w_j$.
\end{proof}

\begin{lemma}\label{lem:Szlm}
For every $A\in V$ and $\pi\in R^*$, we have $A\der{}^{*}_{\Glm}\pi$ if and only if $A\lmder{\pi}w$ for some $w\in\Sigma^*$. In particular, $L(\Glm)=\Szlm(G)$.
\end{lemma}

\begin{proof}
We proceed by induction on $|\pi|$; the case $\pi=\lambda$ is void on both sides, since a derivation from $A$ needs at least one rule and every word derived in $\Glm$ from $A$ begins with a label. Let $\pi=r\pi'$. If $r$ is not a rule for $A$, both statements fail. Otherwise $r: A\rightarrow x_0B_1x_1\cdots B_mx_m$ with $x_j\in\Sigma^*$, and $A\lmder{r\pi'}w$ holds if and only if $x_0B_1x_1\cdots B_mx_m\lmder{\pi'}w$, which by Lemma~\ref{lem:decomp} holds if and only if $\pi'=\pi_1\cdots\pi_m$ with $B_j\lmder{\pi_j}w_j$ for every $j$. By the induction hypothesis, the last condition is equivalent to $B_j\der{}^{*}_{\Glm}\pi_j$ for every $j$, that is, to $B_1\cdots B_m\der{}^{*}_{\Glm}\pi'$. Since the only rule of $\Glm$ that produces the terminal $r$ is $A\rightarrow rB_1\cdots B_m$, this is in turn equivalent to $A\der{}^{*}_{\Glm}r\pi'$.
\end{proof}

\subsection{Petri nets and Petri net controlled grammars}

A \emph{Petri net} is a quadruple $(P,T,F,\phi)$, where $P$ and $T$ are disjoint finite sets of places and transitions, $F\subseteq(P\times T)\cup(T\times P)$ is the set of arcs, and $\phi:F\rightarrow\Nat\setminus\{0\}$ is the weight function, extended by $\phi(x,y)=0$ for $(x,y)\notin F$. A \emph{marking} is a mapping $\mu:P\rightarrow\Nat$. A transition $t$ is \emph{enabled} at $\mu$ if $\mu(p)\geq\phi(p,t)$ for all $p\in P$, and its firing yields the marking $\mu'(p)=\mu(p)-\phi(p,t)+\phi(t,p)$, written $\mu\xrightarrow{t}\mu'$. A word $\nu=t_1\cdots t_n\in T^*$ is an \emph{occurrence sequence} enabled at $\mu_0$ and finished at $\mu_n$ if $\mu_{i-1}\xrightarrow{t_i}\mu_i$ for $1\leq i\leq n$.

The \emph{context-free Petri net} of a grammar $G=(V,\Sigma,S,R)$ \citep{dassow2010bounded,turaev2010thesis} is the net $N=(P,T,F,\phi,\beta,\gamma,\iota)$ whose places are labeled bijectively by the nonterminals through $\beta:P\rightarrow V$, whose transitions are labeled bijectively by the rules through $\gamma:T\rightarrow R$, with an arc of weight $1$ from $\beta^{-1}(A)$ to $\gamma^{-1}(r)$ for each rule $r: A\rightarrow\alpha$, an arc of weight $|\alpha|_B$ from $\gamma^{-1}(r)$ to $\beta^{-1}(B)$ whenever $|\alpha|_B>0$, and the initial marking $\iota$ with one token on $\beta^{-1}(S)$ and no token elsewhere. The following correspondence is the basis of the whole theory.

\begin{proposition}[\cite{dassow2010bounded,turaev2010thesis}]\label{prop:cfPN}
Let $N$ be the context-free Petri net of $G$. For every $\pi\in R^*$, there is a word $w\in\Sigma^*$ with $S\der{\pi}w$ if and only if $\gamma^{-1}(\pi)$ is an occurrence sequence of $N$ enabled at $\iota$ and finished at the zero marking.
\end{proposition}

\begin{definition}[\cite{dassow2008kpn,dassow2010bounded}]\label{def:kPN}
Let $N=(P,T,F,\phi,\beta,\gamma,\iota)$ be the context-free Petri net of $G$ and let $k\geq1$. A \emph{$k$-Petri net} with respect to $G$ is a net $N_k=(P\cup Q,T,F\cup E,\varphi,\gamma,\mu_0,\tau)$ obtained by adding a set $Q=\{q_1,\ldots,q_k\}$ of new places, called \emph{counters}, and the arcs
\[
E=\{(t,q_i)\mid t\in T^i_1,\ 1\leq i\leq k\}\cup\{(q_i,t)\mid t\in T^i_2,\ 1\leq i\leq k\}
\]
of weight $1$, where $T^i_1,T^i_2\subseteq T$ satisfy $T^i_l\cap T^j_l=\emptyset$ for $l\in\{1,2\}$ and $i\neq j$, $T^i_1\cap T^j_2=\emptyset$ for $1\leq i<j\leq k$, and $T^i_1=\emptyset$ if and only if $T^i_2=\emptyset$; the weights on $F$ are those of $N$, the initial marking $\mu_0$ extends $\iota$ by $\mu_0(q_i)=0$, and the \emph{final marking} $\tau$ is zero on every place of $P\cup Q$. A \emph{$k$-Petri net controlled grammar} ($k$-PNCG) is a pair $(G,N_k)$, and its language $L(G,N_k)$ consists of all $w\in\Sigma^*$ for which there is a derivation $S\der{\pi}w$ such that $\gamma^{-1}(\pi)$ is an occurrence sequence of $N_k$ enabled at $\mu_0$ and finished at $\tau$.
\end{definition}

\begin{remark}\label{rem:kPN-conditions}
Definition~\ref{def:kPN} reproduces literally the conditions of Definition~2 in \cite{dassow2010bounded}. The prose of that paper describes the additional places as having disjoint pre-sets and post-sets, which suggests the stronger reading in which also $T^i_1\cap T^j_2=\emptyset$ for $i>j$ and $T^i_1\cap T^i_2=\emptyset$; the literal conditions admit, for instance, a transition that consumes a token from $q_1$ and produces one into $q_2$. None of our results depends on the choice of reading. Lemma~\ref{lem:counters} uses only the conditions $T^i_l\cap T^j_l=\emptyset$, which hold in both readings, and the nets constructed in the proof of Theorem~\ref{thm:backward} connect every transition with at most one counter by a single arc, so they satisfy the stronger reading as well.
\end{remark}

Since the sets $T^1_2,\ldots,T^k_2$ are pairwise disjoint, every transition consumes from at most one counter, and since $T^1_1,\ldots,T^k_1$ are pairwise disjoint, it produces into at most one counter. Let $\U=\{e_i,-e_i\mid 1\leq i\leq k\}\subseteq\Int^k$. We associate with every transition $t$ its \emph{counter word} $\eta(t)\in\U^*$ of length at most two, namely $-e_i$ if $t\in T^i_2$ (and $\lambda$ if $t$ belongs to no $T^i_2$), followed by $e_j$ if $t\in T^j_1$ (and $\lambda$ if $t$ belongs to no $T^j_1$), and we extend $\eta$ to a morphism $T^*\rightarrow\U^*$; for a rule $r$ we write $\eta(r)$ for $\eta(\gamma^{-1}(r))$.

\subsection{Runs and grammar-controlled vector addition systems}

For $s\in\Nat^k$ and a word $u=a_1a_2\cdots a_n$ over a finite set $A\subseteq\Int^k$, we say that $u$ is a \emph{run} from $s$ to $t$, and write $\run{s}{u}{t}$, if $s+a_1+\cdots+a_j\in\Nat^k$ for every $0\leq j\leq n$ and $s+a_1+\cdots+a_n=t$. Grammar-controlled vector addition systems were introduced by \citet{lst2015} as the context-free counterpart of vector addition systems, and they are the model in which the one-dimensional case of pushdown reachability was solved by \citet{biziere2025}.

\begin{definition}\label{def:GVAS}
A \emph{$k$-dimensional grammar-controlled vector addition system} ($k$-GVAS) is a context-free grammar $H=(X,A,S_H,P_H)$ whose terminal alphabet $A$ is a finite subset of $\Int^k$. The \emph{reachability problem} for $k$-GVAS asks, for a given $k$-GVAS $H$ and vectors $s,t\in\Nat^k$, whether $\run{s}{u}{t}$ for some $u\in L(H)$; its \emph{zero reachability} version is the special case $s=t=0$. Vectors are encoded in binary.
\end{definition}

GVAS are known to be equivalent to vector addition systems operating on a pushdown stack \cite{lst2015}, and the translations are effective in both directions \cite{biziere2025}. The translations are folklore and preserve the dimension; since the transfer of lower bounds in Section~\ref{sec:consequences} depends on the dimension, we record them with the dimension made explicit.

\begin{definition}\label{def:PVASS}
A \emph{$d$-dimensional pushdown vector addition system with states} ($d$-PVASS) is a triple $\mathcal{V}=(Q,\Gamma,\Delta)$, where $Q$ is a finite set of states, $\Gamma$ is a finite stack alphabet, and $\Delta\subseteq Q\times\mathit{Op}\times\Int^d\times Q$ is a finite set of transitions with $\mathit{Op}=\{\mathrm{nop}\}\cup\{\mathrm{push}(g),\mathrm{pop}(g)\mid g\in\Gamma\}$. A configuration is a triple $(p,z,c)\in Q\times\Gamma^*\times\Nat^d$, and a transition $(p,o,v,q)$ leads from $(p,z,c)$ to $(q,z',c+v)$ if $c+v\in\Nat^d$ and $z'=z$ for $o=\mathrm{nop}$, $z'=zg$ for $o=\mathrm{push}(g)$, and $z=z'g$ for $o=\mathrm{pop}(g)$. The \emph{reachability problem} asks, for given $\mathcal{V}$, $p,q\in Q$ and $s,t\in\Nat^d$, whether $(q,\lambda,t)$ is reachable from $(p,\lambda,s)$.
\end{definition}

Initial and target configurations with nonempty stacks reduce to this form by new states that push the initial stack content and pop the target content with the zero vector, so the restriction to empty stacks loses nothing and adds no counter.

\begin{lemma}\label{lem:pvass}
For every $d\geq1$, the reachability problems for $d$-PVASS and for $d$-GVAS are polynomial-time interreducible, and the reductions preserve the dimension $d$.
\end{lemma}

\begin{proof}
\emph{From GVAS to PVASS.} Let $H=(X,A,S_H,P_H)$ be a $d$-GVAS. We construct a top-down parser with counters: its stack alphabet is $X\cup A$, and its states are $q_0$, $q$, $q_f$ and intermediate states for pushing right sides. From $q_0$ it pushes $S_H$ and moves to $q$; in $q$ it may pop a nonterminal $Y$ and push the right side of a production for $Y$ in reverse order, so that its first symbol is on top, all with the zero vector; in $q$ it may pop a terminal $a\in A$ with the vector $a$; and it may move from $q$ to $q_f$ with $\mathrm{nop}$ and the zero vector. State $q_f$ has no outgoing transitions. In every configuration in state $q$ the stack, read from top to bottom, is the unprocessed part of a sentential form of a leftmost derivation from $S_H$, and the vectors are applied exactly when terminals are popped, that is, in the left-to-right order of the generated word. Hence $(q_f,\lambda,t)$ is reachable from $(q_0,\lambda,s)$ if and only if $\run{s}{u}{t}$ for some $u\in L(H)$. The dimension is $d$, and the number of states and transitions is linear in the size of $H$.

\emph{From PVASS to GVAS.} Let $\mathcal{V}=(Q,\Gamma,\Delta)$ be a $d$-PVASS. We use the classical triple construction: the $d$-GVAS $H_{\mathcal{V}}$ has nonterminals $X_{p,q}$ for $p,q\in Q$ and the productions
\[
X_{p,p}\rightarrow\lambda,\qquad X_{p,q}\rightarrow v,\qquad X_{p,q}\rightarrow X_{p,r}X_{r,q},\qquad X_{p,q}\rightarrow v\,X_{p',q'}\,v',
\]
for all $p,q,r\in Q$, all $(p,\mathrm{nop},v,q)\in\Delta$, and all pairs $(p,\mathrm{push}(g),v,p'),(q',\mathrm{pop}(g),v',q)\in\Delta$ with the same $g$. Call a sequence of transitions \emph{balanced} if its push and pop operations form a well-nested word in which every pop removes the symbol pushed by the matching push. A balanced sequence leading from $p$ to $q$ is empty (and then $p=q$), a single $\mathrm{nop}$ transition, the concatenation of two shorter nonempty balanced sequences, or a push, followed by a balanced sequence, followed by the matching pop; by induction on the length of sequences and of derivations it follows that $X_{p,q}$ generates exactly the words of vectors of balanced sequences from $p$ to $q$, in their order. A run from $(p,\lambda,s)$ to $(q,\lambda,t)$ is a balanced sequence whose vector word $u$ satisfies $\run{s}{u}{t}$, since a stack that is empty at the start and at the end forces balance, and the condition $c+v\in\Nat^d$ depends only on the vectors. Hence the instance $(\mathcal{V},p,q,s,t)$ is positive if and only if $\run{s}{u}{t}$ for some $u$ generated by $X_{p,q}$, which is reachability for $H_{\mathcal{V}}$ with start symbol $X_{p,q}$. The dimension is $d$, and the size of $H_{\mathcal{V}}$ is $O(|Q|^3+|\Delta|^2)$.
\end{proof}

By Lemma~\ref{lem:pvass}, the decidability results of \citet{biziere2025} for $d=1$ and of \citet{guttenberg2026} for all $d$, as well as all lower bounds for PVASS of a fixed dimension, apply to $d$-GVAS without change of dimension.

\begin{lemma}\label{lem:zero}
For every $k$, the reachability problem for $k$-GVAS reduces in polynomial time to its zero reachability version, with the dimension preserved.
\end{lemma}

\begin{proof}
Let $H$, $s$ and $t$ be given, and let $c$ be the largest entry of $s$ and $t$. For $u\in\U$ and $0\leq j\leq\lceil\log_2(c+1)\rceil$ we add nonterminals $[u]_j$ with the rules $[u]_0\rightarrow u$ and $[u]_j\rightarrow[u]_{j-1}[u]_{j-1}$, so that $[u]_j$ generates exactly the word $u^{2^j}$. For $n\in\Nat$ with binary expansion $n=\sum_{j\in J}2^j$, let $[u]^{(n)}$ be the concatenation of the nonterminals $[u]_j$, $j\in J$, in increasing order of $j$, which generates exactly $u^n$. We add a new start symbol $S'$ with the single rule
\[
S'\rightarrow[e_1]^{(s_1)}\cdots[e_k]^{(s_k)}\ S_H\ [-e_1]^{(t_1)}\cdots[-e_k]^{(t_k)},
\]
and call the resulting $k$-GVAS $H'$; its size is polynomial in the size of the input. A word of $L(H')$ has the form $xuy$ with $u\in L(H)$, where $x$ consists of $s_i$ copies of $e_i$ for every $i$ and $y$ of $t_i$ copies of $-e_i$ for every $i$. Since $x$ contains only increments, $\run{0}{x}{s}$ always holds. Since $y$ contains only decrements, $\run{v}{y}{0}$ holds if and only if $v=t$, because the final value is $v-t$ and all intermediate values lie between $v$ and $v-t$. Hence $\run{0}{xuy}{0}$ if and only if $\run{s}{u}{t}$.
\end{proof}

\section{Leftmost Petri net controlled grammars}\label{sec:leftmost}

Leftmost derivations have a long and instructive history in regulated rewriting. Regular control combined with leftmost derivations yields only the context-free languages \citep{ginsburg1968}, whereas for matrix grammars the leftmost restriction can be defined in twelve different ways, seven of which, and three more up to a morphism and an intersection with a regular set, characterize the recursively enumerable languages \citep{dfp1999}; \citet{fernau2000} gives a systematic treatment of regulated grammars under leftmost derivation. In matrix grammars this variety arises because the leftmost condition interacts with the grouping of rules into matrices. In a Petri net controlled grammar, however, the control is exercised by a device outside the grammar, which only observes the sequence of applied rules, so the derivation mode of the underlying context-free grammar can be restricted directly, and the ordinary leftmost mode is the natural one: it is the mode under which the set of observable rule sequences is the left Szilard language.

\begin{definition}\label{def:lmPNCG}
The \emph{leftmost language} of a $k$-PNCG $(G,N_k)$ is the set $\Llm(G,N_k)$ of all $w\in\Sigma^*$ for which there is a leftmost derivation $S\lmder{\pi}w$ such that $\gamma^{-1}(\pi)$ is an occurrence sequence of $N_k$ enabled at $\mu_0$ and finished at $\tau$. We denote by $\PNlm{k}$ and $\PNlml{k}$ the families of leftmost languages of $k$-PNCGs without and with erasing rules, respectively.
\end{definition}

Since every leftmost derivation is a derivation, $\Llm(G,N_k)\subseteq L(G,N_k)$ for every $k$-PNCG; the inclusion can be strict, and the restriction can even change a nonempty language into the empty one, as the following example shows.

\begin{figure}[!hb]
\centering
\includegraphics{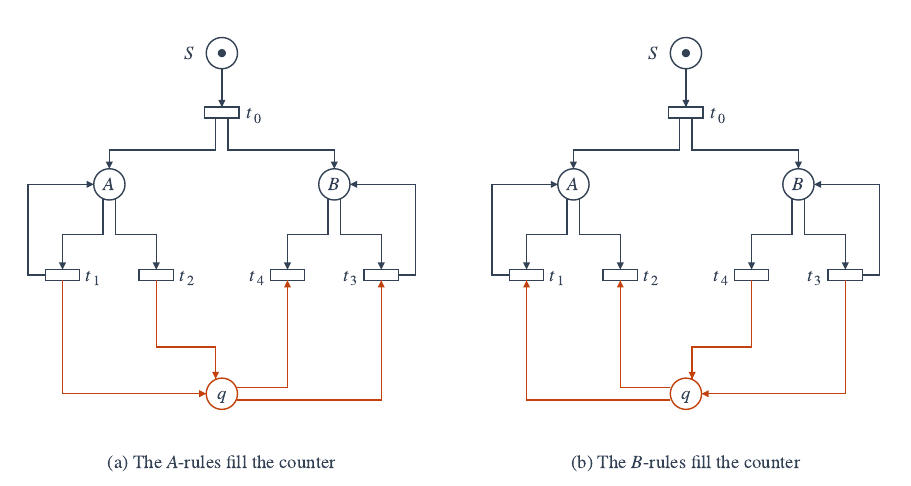}
\caption{The $1$-Petri nets $N^{+}$ (a) and $N^{-}$ (b) of Example~\ref{ex:orientation}. Circles are places and bars are transitions, $t_i$ being labeled by the rule $r_i$; the token marks the initial marking, and the counter $q$ and its arcs are drawn in terracotta. Every leftmost derivation applies $t_1$ or $t_2$ immediately after $t_0$, while $q$ is still empty, which is possible in (a) and impossible in (b).}
\label{fig:orientation}
\end{figure}

\begin{example}\label{ex:orientation}
Let $G$ have the rules
\[
r_0: S\rightarrow AB,\quad r_1: A\rightarrow aAb,\quad r_2: A\rightarrow ab,\quad r_3: B\rightarrow cB,\quad r_4: B\rightarrow c,
\]
so that $L(G)=\{a^nb^nc^m\mid n,m\geq1\}$, and let $t_i=\gamma^{-1}(r_i)$. Let $N^{+}$, shown in Figure~\ref{fig:orientation}(a), be the $1$-Petri net with $T^1_1=\{t_1,t_2\}$ and $T^1_2=\{t_3,t_4\}$, in which the $A$-rules fill the counter and the $B$-rules empty it, and let $N^{-}$, shown in Figure~\ref{fig:orientation}(b), be the $1$-Petri net with the roles exchanged, $T^1_1=\{t_3,t_4\}$ and $T^1_2=\{t_1,t_2\}$. In both nets the final marking forces the number of applications of $A$-rules to equal the number of applications of $B$-rules, and in a terminal derivation these numbers are the exponents $n$ and $m$, so $L(G,N^{\pm})\subseteq\{a^nb^nc^n\mid n\geq1\}$. The derivation $r_0r_1^{n-1}r_2r_3^{n-1}r_4$ is leftmost and is accepted by $N^{+}$, since the counter rises to $n$ and returns to $0$, so $\Llm(G,N^{+})=L(G,N^{+})=\{a^nb^nc^n\mid n\geq1\}$. For $n=2$, for instance, the derivation $S\lmder{r_0}AB\lmder{r_1}aAbB\lmder{r_2}aabbB\lmder{r_3}aabbcB\lmder{r_4}aabbcc$ fires $t_0,t_1,t_2,t_3,t_4$ in this order, and the counter of $N^{+}$, starting at $0$, holds $0,1,2,1,0$ after the five steps, so the final marking is reached. In $N^{-}$, the derivation $r_0r_3^{n-1}r_4r_1^{n-1}r_2$ is accepted, so $L(G,N^{-})=\{a^nb^nc^n\mid n\geq1\}$ as well. Every leftmost derivation, however, must rewrite $A$ immediately after $r_0$, because $A$ is the leftmost nonterminal of $AB$, and at that moment the counter is empty, so neither $t_1$ nor $t_2$ is enabled in $N^{-}$ and $\Llm(G,N^{-})=\emptyset$. The first net shows that $\PNlm{1}$ contains a non-context-free language, and the pair shows that, for a fixed grammar, the orientation of a counter matters under leftmost derivation although it does not matter under unrestricted derivation in this case.
\end{example}

The next lemma isolates what the control net contributes beyond the grammar: by Proposition~\ref{prop:cfPN} the places of the context-free Petri net never block a derivation, so only the counters do, and they behave as a vector addition system driven by the counter words of the applied rules.

\begin{lemma}\label{lem:counters}
Let $(G,N_k)$ be a $k$-PNCG and let $S\der{\pi}w$ with $w\in\Sigma^*$ be a derivation of $G$, leftmost or not. Then $\gamma^{-1}(\pi)$ is an occurrence sequence of $N_k$ enabled at $\mu_0$ and finished at $\tau$ if and only if $\run{0}{\eta(\pi)}{0}$.
\end{lemma}

\begin{proof}
Let $\pi=r_1\cdots r_n$ and $t_i=\gamma^{-1}(r_i)$. The arcs of $E$ connect transitions only with counters, so the restriction to $P$ of any marking reached in $N_k$ evolves exactly as the marking of $N$, and the restriction to $Q$, read as a vector of $\Nat^k$, changes by the sum of the letters of $\eta(t)$ when $t$ fires. By Proposition~\ref{prop:cfPN}, $t_1\cdots t_n$ is an occurrence sequence of $N$ from $\iota$ to the zero marking, so each $t_i$ is enabled as far as the places of $P$ are concerned, and the places of $P$ are empty at the end. It remains to consider the counters. Let $c\in\Nat^k$ be the counter vector before $t_i$ fires. If $t_i$ belongs to no set $T^j_2$, it needs no token from a counter, and the letters of $\eta(t_i)$ are increments, so all intermediate values stay in $\Nat^k$. If $t_i\in T^j_2$, then $j$ is unique, $t_i$ is enabled on the counters if and only if $c_j\geq1$, which is the condition that $c-e_j\in\Nat^k$, and the possible subsequent increment keeps the value in $\Nat^k$. Hence the whole sequence is enabled if and only if every prefix of $\eta(\pi)$ leads from $0$ to a vector in $\Nat^k$, and it finishes at $\tau$ if and only if, in addition, the final counter vector is $0$.
\end{proof}

\begin{corollary}\label{cor:charlm}
For every $k$-PNCG $(G,N_k)$, the leftmost language $\Llm(G,N_k)$ is nonempty if and only if there is $\pi\in\Szlm(G)$ with $\run{0}{\eta(\pi)}{0}$.
\end{corollary}

\begin{proof}
By Definition~\ref{def:lmPNCG}, $\Llm(G,N_k)\neq\emptyset$ if and only if some $\pi\in\Szlm(G)$ yields an occurrence sequence $\gamma^{-1}(\pi)$ of $N_k$ from $\mu_0$ to $\tau$, and Lemma~\ref{lem:counters} translates this condition into $\run{0}{\eta(\pi)}{0}$.
\end{proof}

\section{The bridge theorem}\label{sec:bridge}

We now show that the emptiness problem for leftmost $k$-PNCGs and the reachability problem for $k$-GVAS are the same problem up to polynomial-time reductions which preserve the number $k$, so that the number of counters of the control net corresponds exactly to the dimension of the vector addition system. The forward direction reads the left Szilard grammar as a vector addition system; the backward direction has to overcome the fact that a GVAS applies its vectors in the order of the generated word, whereas a leftmost PNCG applies its counter operations in the order of the derivation, which is the preorder of the derivation tree.

\subsection{From leftmost PNCGs to GVAS}

\begin{theorem}\label{thm:forward}
For every $k$-PNCG $(G,N_k)$ one can construct in polynomial time a $k$-GVAS $H_G$ such that $\Llm(G,N_k)\neq\emptyset$ if and only if $\run{0}{u}{0}$ for some $u\in L(H_G)$.
\end{theorem}

\begin{proof}
Let $G=(V,\Sigma,S,R)$ and define $H_G=(V,\U,S,P_G)$ with
\[
P_G=\{A\rightarrow\eta(r)\,\nt(\alpha)\mid r: A\rightarrow\alpha\in R\}.
\]
The grammar $H_G$ arises from the left Szilard grammar $\Glm$ by substituting the word $\eta(r)$ for each terminal $r$, so $L(H_G)=\eta(L(\Glm))=\eta(\Szlm(G))$ by Lemma~\ref{lem:Szlm}. By Corollary~\ref{cor:charlm}, $\Llm(G,N_k)\neq\emptyset$ if and only if $\run{0}{\eta(\pi)}{0}$ for some $\pi\in\Szlm(G)$, that is, if and only if $\run{0}{u}{0}$ for some $u\in L(H_G)$. Every rule of $H_G$ is at most two symbols longer than the corresponding rule of $G$, and $H_G$ has the dimension $k$.
\end{proof}

\begin{remark}\label{rem:general-nets}
The proof uses only two features of $N_k$: the transitions are labeled bijectively by the rules, and the restriction of the net to the places of $P$ is the context-free Petri net of $G$. For any net with these two features, in particular for nets whose additional places carry arcs of arbitrary weights and are shared arbitrarily among transitions, the same construction applies with $\eta(t)$ replaced by the two-letter word consisting of $-\varphi(\cdot,t)$ followed by $\varphi(t,\cdot)$, both restricted to the additional places, the first letter accounting for enabling; it yields a GVAS whose dimension is the number of additional places. Nets with $\lambda$-labeled transitions or non-injective labelings require a different treatment, since a rule application may then correspond to several transitions or be interleaved with silent ones.
\end{remark}

\subsection{From GVAS to leftmost PNCGs}

For $a\in\Int^k$ let $a^{+}$ and $a^{-}$ be the vectors with components $\max(a_i,0)$ and $\max(-a_i,0)$, so that $a=a^{+}-a^{-}$, and define the \emph{unit expansion}
\[
\nu(a)=(-e_1)^{a^{-}_1}\cdots(-e_k)^{a^{-}_k}\,e_1^{a^{+}_1}\cdots e_k^{a^{+}_k}\in\U^*,
\]
extended to a morphism from $A^*$ to $\U^*$ for any finite $A\subseteq\Int^k$; note that $\nu(0)=\lambda$.

\begin{lemma}\label{lem:unit}
For every finite $A\subseteq\Int^k$, $u\in A^*$ and $s,t\in\Nat^k$, we have $\run{s}{u}{t}$ if and only if $\run{s}{\nu(u)}{t}$.
\end{lemma}

\begin{proof}
It suffices to show that for $c\in\Nat^k$ and $a\in\Int^k$ the single step $c+a\in\Nat^k$ holds if and only if all intermediate values along $\nu(a)$ lie in $\Nat^k$; the claim then follows by concatenation, since both runs pass through the same values after each letter of $u$. Along $\nu(a)$ the decrements come first and only decrease the components $i$ with $a_i<0$, the lowest value reached in component $i$ being $c_i-a^{-}_i=c_i+a_i$, and the increments that follow only increase the values. Hence the intermediate values stay in $\Nat^k$ if and only if $c_i+a_i\geq0$ for every $i$ with $a_i<0$, which is the condition $c+a\in\Nat^k$.
\end{proof}

\begin{theorem}\label{thm:backward}
For every $k$-GVAS $H$ one can construct in polynomial time a $k$-PNCG $(G,N_k)$ without erasing rules such that $\Llm(G,N_k)\neq\emptyset$ if and only if $\run{0}{u}{0}$ for some $u\in L(H)$.
\end{theorem}

\begin{proof}
Let $H=(X,A,S_H,P_H)$, let $c$ be the largest absolute value of an entry of a vector in $A$, and let $m=\lceil\log_2(c+1)\rceil$. The grammar $G=(V,\{b\},S_H,R)$ has a single terminal $b$, and its nonterminals are the nonterminals of $H$, a nonterminal $\langle a\rangle$ for every $a\in A$, and \emph{gadget} nonterminals $[u]_j$ for $u\in\U$ and $0\leq j\leq m$. Its rules are of three kinds, and Figure~\ref{fig:backward} illustrates them for one production.
\begin{enumerate}[label=(\roman*),leftmargin=*]
\item \emph{Structural rules.} For every production $p: Y\rightarrow y_0Y_1y_1\cdots Y_ny_n$ of $H$ with $Y,Y_1,\ldots,Y_n\in X$ and $y_0,\ldots,y_n\in A^*$, the rule
\[
p': Y\rightarrow h(y_0)Y_1h(y_1)\cdots Y_nh(y_n),
\]
where $h$ is the morphism $a\mapsto\langle a\rangle$, if this right side is nonempty, and the rule $p': Y\rightarrow b$ if it is empty.
\item \emph{Expansion rules.} For every $a\in A\setminus\{0\}$, the single rule
\[
\langle a\rangle\rightarrow[-e_1]^{(a^{-}_1)}\cdots[-e_k]^{(a^{-}_k)}\,[e_1]^{(a^{+}_1)}\cdots[e_k]^{(a^{+}_k)},
\]
where $[u]^{(n)}$ is the concatenation of the nonterminals $[u]_j$ over the binary digits $j$ of $n$, as in the proof of Lemma~\ref{lem:zero}; and, if $0\in A$, the rule $\langle0\rangle\rightarrow b$.
\item \emph{Gadget rules.} For every $u\in\U$, the rules $[u]_j\rightarrow[u]_{j-1}[u]_{j-1}$ for $1\leq j\leq m$, and the \emph{leaf rule} $\ell_u: [u]_0\rightarrow b$.
\end{enumerate}
\begin{figure}[!hb]
\centering
\includegraphics{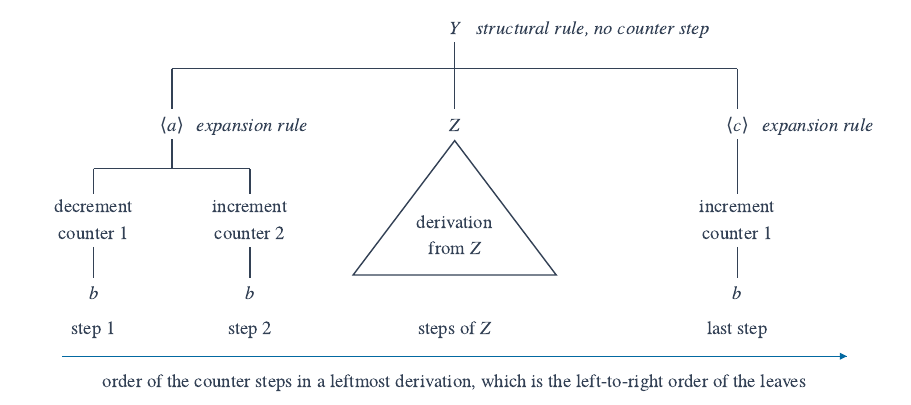}
\caption{The construction of Theorem~\ref{thm:backward} for a production $Y\rightarrow a\,Z\,c$ of $H$ with $a=-e_1+e_2$ and $c=e_1$. The structural rule for $Y$ and the expansion rules for $\langle a\rangle$ and $\langle c\rangle$ carry no counter operations; each leaf rule performs one unit step and emits the terminal $b$. A leftmost derivation applies the leaf rules in the left-to-right order of the leaves, which is the order of the vectors in the word generated by $H$.}
\label{fig:backward}
\end{figure}
No rule of $G$ is erasing. The $k$-Petri net $N_k$ is the context-free Petri net of $G$ with counters $q_1,\ldots,q_k$, where $T^i_1=\{\gamma^{-1}(\ell_{e_i})\}$ and $T^i_2=\{\gamma^{-1}(\ell_{-e_i})\}$ for $1\leq i\leq k$, and no other transition is connected with a counter. These sets are nonempty and pairwise disjoint, so $N_k$ satisfies Definition~\ref{def:kPN}, and $\eta(\ell_u)=u$ while $\eta(r)=\lambda$ for every other rule $r$. The size of $G$ is polynomial in the size of $H$, because every expansion rule has at most $2k(m+1)$ symbols on its right side and there are $2k(m+1)$ gadget nonterminals.

Every nonterminal $\langle a\rangle$ and $[u]_j$ has exactly one rule, so it has exactly one terminal derivation, and by Lemma~\ref{lem:decomp} its unique leftmost derivation $\pi$ satisfies $\eta(\pi)=u^{2^j}$ for $[u]_j$ and $\eta(\pi)=\nu(a)$ for $\langle a\rangle$; for the latter we use that $[u]^{(n)}$ contributes $u^n$ and that the order of the blocks in the expansion rule is the order of the letters of $\nu(a)$. We now show, for every $Y\in X$, the following two statements by induction on the length of derivations:
\begin{enumerate}[label=(\alph*),leftmargin=*]
\item if $Y\der{}^{*}_H u$ with $u\in A^*$, then $Y\lmder{\pi}b^q$ in $G$ for some $\pi$ and $q$ with $\eta(\pi)=\nu(u)$;
\item if $Y\lmder{\pi}b^q$ in $G$, then $Y\der{}^{*}_H u$ for some $u\in A^*$ with $\eta(\pi)=\nu(u)$.
\end{enumerate}
For (a), let the derivation in $H$ begin with $p: Y\rightarrow y_0Y_1y_1\cdots Y_ny_n$ and continue with derivations $Y_j\der{}^{*}_H u_j$, so that $u=y_0u_1y_1\cdots u_ny_n$. By the induction hypothesis there are leftmost derivations $Y_j\lmder{\pi_j}b^{q_j}$ with $\eta(\pi_j)=\nu(u_j)$, and every occurrence of $\langle a\rangle$ has its unique leftmost derivation with counter word $\nu(a)$. Composing these derivations in the order of the right side of $p'$, which is allowed by Lemma~\ref{lem:decomp}, gives a leftmost derivation $Y\lmder{\pi}b^q$ with $\pi=p'\pi'$, and since $\eta(p')=\lambda$ and $\eta$ is a morphism,
\[
\eta(\pi)=\nu(y_0)\,\nu(u_1)\,\nu(y_1)\cdots\nu(u_n)\,\nu(y_n)=\nu(u).
\]
For (b), the first rule of $\pi$ is a structural rule $p'$ for $Y$, the only rules with left side $Y$. If $p'$ is $Y\rightarrow b$, then $\pi=p'$, $\eta(\pi)=\lambda$, and $Y\rightarrow\lambda$ is a production of $H$, so $u=\lambda$ works. Otherwise, by Lemma~\ref{lem:decomp}, the rest of $\pi$ splits into leftmost derivations of the symbols of the right side of $p'$ in their order; those of the nonterminals $\langle a\rangle$ have counter words $\nu(a)$, and those of the nonterminals $Y_j$ have, by the induction hypothesis, counter words $\nu(u_j)$ for some $Y_j\der{}^{*}_H u_j$. The same computation as in (a) shows that $\eta(\pi)=\nu(y_0u_1y_1\cdots u_ny_n)$, and $Y\der{}^{*}_H y_0u_1y_1\cdots u_ny_n$.

By (a), (b) and Lemma~\ref{lem:Szlm}, the set $\eta(\Szlm(G))$ coincides with $\nu(L(H))$. Therefore, by Corollary~\ref{cor:charlm} and Lemma~\ref{lem:unit}, $\Llm(G,N_k)\neq\emptyset$ if and only if $\run{0}{\nu(u)}{0}$ for some $u\in L(H)$, if and only if $\run{0}{u}{0}$ for some $u\in L(H)$.
\end{proof}

The structural rules of the construction carry no counter operations at all, and every counter operation is performed by a leaf rule (Figure~\ref{fig:backward}), whose position in the left Szilard word is the position of its leaf in the left-to-right order of the derivation tree. This is the device by which the preorder of a leftmost derivation is made to agree with the order of the generated word, and it is the reason why the dimension is not increased.

\subsection{The main result}

\begin{theorem}[Bridge theorem]\label{thm:bridge}
For every $k\geq1$, the emptiness problem for leftmost $k$-Petri net controlled grammars and the reachability problem for $k$-dimensional grammar-controlled vector addition systems are polynomial-time interreducible, and the reductions preserve $k$. The emptiness problem remains equally hard when it is restricted to grammars without erasing rules.
\end{theorem}

\begin{proof}
The reduction from emptiness to reachability is Theorem~\ref{thm:forward}, which produces an instance of zero reachability. The reduction from reachability to emptiness is Lemma~\ref{lem:zero} followed by Theorem~\ref{thm:backward}, which produces a grammar without erasing rules.
\end{proof}

\section{First consequences}\label{sec:consequences}

The bridge theorem transfers every result on the reachability problem for pushdown vector addition systems to leftmost Petri net controlled grammars, with the number of counters in the role of the dimension. We record the consequences that follow at once; the complexity table of Section~\ref{sec:table} will set them against the unrestricted mode.

\begin{corollary}\label{cor:decidable}
The emptiness problem for leftmost $k$-Petri net controlled grammars is decidable for every $k\geq1$, and it is decidable for $k=1$ by the one-dimensional procedure of \citet{biziere2025}.
\end{corollary}

\begin{proof}
By Theorem~\ref{thm:forward}, the problem reduces to the reachability problem for $k$-GVAS, which reduces to reachability for $k$-PVASS by Lemma~\ref{lem:pvass} and is decidable by \citet{guttenberg2026}. For $k=1$, \citet{biziere2025} decide reachability for one-dimensional GVAS directly.
\end{proof}

\citet{guttenberg2026} state that their algorithm has hyper-Ackermannian complexity, and \citet{biziere2025} show that one-dimensional reachability is elementary as soon as it is elementary for the subclass of thin one-dimensional GVAS; both statements carry over to leftmost $k$-PNCGs and leftmost $1$-PNCGs, respectively.

\begin{corollary}\label{cor:lower}
The emptiness problem for leftmost Petri net controlled grammars without erasing rules, with the number of counters part of the input, is Ackermann-hard. For every $d\geq3$, it is $\mathcal{F}_d$-hard already for leftmost $(\lfloor d/2\rfloor+6)$-PNCGs without erasing rules.
\end{corollary}

\begin{proof}
A $d$-dimensional vector addition system with states ($d$-VASS) is a $d$-PVASS without stack operations, so reachability for VASS, which is Ackermann-hard \citep{czerwinski2021ack,leroux2021}, reduces to reachability for PVASS without change of dimension; this gives the first statement, which improves the earlier non-elementary lower bound for reachability in vector addition systems with a stack \citep{lazic2013}. The second statement follows from Theorem~3 in \cite{czerwinski2023}, by which reachability for $(\lfloor d/2\rfloor+6)$-PVASS is $\mathcal{F}_d$-hard for $d\geq3$. In both cases we compose the reduction from PVASS to GVAS of Lemma~\ref{lem:pvass} with the backward reduction of Theorem~\ref{thm:bridge}; both run in polynomial time, preserve the dimension, accept vectors in binary, and the second produces grammars without erasing rules.
\end{proof}

The index of derivations gives a second, older route to decidability, which covers the whole class of thin grammars. The \emph{index} of a derivation is the largest number of occurrences of nonterminals in its sentential forms, and a derivation tree has \emph{index at most $K$} if some derivation with this tree, in some order of rewriting, has index at most $K$. For a $k$-PNCG $(G,N_k)$ and $K\geq1$, let $\Llm^{(K)}(G,N_k)$ be the set of words $w$ that have an accepted leftmost derivation whose derivation tree has index at most $K$. Following \citet{biziere2025}, we call $G$ \emph{thin} if there is no nonterminal $Y$ with $Y\der{}^{*}\alpha Y\beta Y\gamma$ for some words $\alpha,\beta,\gamma$, and we let $\mu_G$ be the largest number of occurrences of nonterminals on the right side of a rule of $G$, or $1$ if this number is $0$.

\begin{proposition}\label{prop:finite-index}
Let $(G,N_k)$ be a $k$-PNCG with $G=(V,\Sigma,S,R)$.
\begin{enumerate}[label=(\roman*),leftmargin=*]
\item For every given $K\geq1$, it is decidable whether $\Llm^{(K)}(G,N_k)=\emptyset$.
\item If $G$ is thin, every derivation tree of $G$ has index at most $K_G=1+(|V|-1)(\mu_G-1)$, so $\Llm(G,N_k)=\Llm^{(K_G)}(G,N_k)$ and the emptiness of $\Llm(G,N_k)$ is decidable through (i).
\end{enumerate}
\end{proposition}

\begin{proof}
(i) A derivation of $\Glm$ and the derivation of $G$ that applies the same rules at the corresponding positions have sentential forms with the same sequence of nonterminals, because the rule $A\rightarrow r\,\nt(\alpha)$ of $\Glm$ and the rule $r: A\rightarrow\alpha$ of $G$ introduce the same nonterminals in the same order; consequently both derivations have the same tree, up to the labels of leaves, and the same index. The grammar $\Glm$ is unambiguous, since the terminal $r$ determines the rule to be applied, so every $\pi\in L(\Glm)$ has exactly one derivation tree, which by Lemma~\ref{lem:Szlm} is the tree of the leftmost derivation of $G$ with rule sequence $\pi$. Therefore $\pi$ belongs to the $K$-index approximation $L^{(K)}(\Glm)$ of \citet{atig2011}, the set of words that have some derivation of index at most $K$, if and only if the tree of this leftmost derivation has index at most $K$. By Lemma~\ref{lem:counters}, $\Llm^{(K)}(G,N_k)\neq\emptyset$ if and only if some word of $\gamma^{-1}(L^{(K)}(\Glm))$ is an occurrence sequence of $N_k$ from $\mu_0$ to $\tau$. Renaming the terminals of $\Glm$ by $\gamma^{-1}$, so that they become the transitions of $N_k$, turns this into the problem of Petri net reachability along the $K$-index approximation of a context-free grammar with given $K$, which is decidable by Corollary~6 and Theorem~3 in Section~2.4 of \cite{atig2011}.

(ii) For a node $x$ of a derivation tree, let $S(x)$ be the set of nonterminals that label $x$ or its descendants, and let $f(x)$ be the least index of a derivation from the label of $x$ with the subtree of $x$ as its tree. We show $f(x)\leq1+(|S(x)|-1)(\mu_G-1)$ by induction on the height of the subtree. Let $x$ be labeled by $Y$ and let $c_1,\ldots,c_m$, $m\leq\mu_G$, be its children labeled by nonterminals. If two different children $c_i$ and $c_j$ had $Y\in S(c_i)\cap S(c_j)$, then $Y$ would derive a sentential form with two occurrences of $Y$, contradicting thinness; hence at most one child, say $c_j$, satisfies $Y\in S(c_j)$, and every other child $c$ satisfies $S(c)\subseteq S(x)\setminus\{Y\}$, so $|S(c)|\leq|S(x)|-1$. If $|S(x)|=1$, all nonterminal descendants are labeled by $Y$, so $m\leq1$ and the subtree is a chain of index $1$. Otherwise, we first apply the rule at $x$, which creates $m\leq\mu_G\leq1+(|S(x)|-1)(\mu_G-1)$ occurrences, then derive the subtrees of the children other than $c_j$ one after another, and finally the subtree of $c_j$. While the subtree of a child $c\neq c_j$ is derived, at most $\mu_G-1$ other occurrences are waiting, so the index is at most $f(c)+\mu_G-1\leq1+(|S(x)|-2)(\mu_G-1)+\mu_G-1=1+(|S(x)|-1)(\mu_G-1)$; while the subtree of $c_j$ is derived, nothing else is waiting, and $f(c_j)\leq1+(|S(c_j)|-1)(\mu_G-1)$ with $S(c_j)\subseteq S(x)$. This proves the bound, and $|S(x)|\leq|V|$ gives $K_G$.
\end{proof}

\citet{biziere2025} show in Claim~5 that every thin grammar is of finite index; part (ii) makes the bound explicit, which matters because the procedure of \citet{atig2011} takes the bound as part of its input. For linear grammars $\mu_G=1$ and $K_G=1$. For a single counter the route is also quantitative: \citet{xue2026} give a nondeterministic algorithm of complexity $\mathcal{F}_{2K}$ for reachability in thin one-dimensional GVAS of index $K$, and since the GVAS $H_G$ of Theorem~\ref{thm:forward} has the nonterminals and derivation trees of $G$, and is therefore thin of index at most $K_G$ whenever $G$ is thin, emptiness for leftmost $1$-PNCGs over thin grammars with $K_G\leq K$ lies in $\mathcal{F}_{2K}$ for every fixed $K\geq2$. The finite-index route is independent of the general decidability of \citet{guttenberg2026}, and it predates it. Being of finite index is not enough for $G$ itself: an ambiguous grammar may generate each of its words by a derivation of small index while also having derivation trees of unbounded index, and under leftmost control every derivation tree is a potential witness, which is why the condition in (ii) is placed on the trees of $G$ rather than on $L(G)$.

\begin{remark}\label{rem:unrestricted}
Under unrestricted derivations, Lemma~\ref{lem:counters} still holds, but the observable rule sequences form the full Szilard language, which is the language of the context-free Petri net \citep{crespi1977}. Emptiness of $L(G,N_k)$ is then the reachability problem for the whole net $N_k$, a Petri net with $|V|+k$ places, which becomes a vector addition system with states of dimension $|V|+k$ once every transition is split into its consuming and its producing half; it is decidable, in Ackermann in general \citep{leroux2019} and in $\mathcal{F}_{\max(|V|+k,3)}$ by the bound of \citet{fu2024} for vector addition systems with states of fixed dimension. Corollary~\ref{cor:unrestricted-emptiness} shows that the Ackermannian lower bound \citep{czerwinski2021ack,leroux2021} survives the restriction to $k$-Petri nets when $k$ is part of the input, whereas for a fixed $k$ the effect of the communication-free nonterminal part remains open (see Section~\ref{sec:conclusion}). The two modes therefore differ in kind: the unrestricted mode is a vector addition problem in which the nonterminals occupy dimensions of their own, whereas the leftmost mode moves the nonterminals into the stack and leaves only the $k$ counters as dimensions.
\end{remark}

\section{Membership}\label{sec:membership}

The emptiness problem is the natural home of the bridge theorem, but the problem that a parser has to solve is membership, and here the leftmost mode shows its second advantage. Under unrestricted derivations the subtrees of a derivation tree may be rewritten in interleaved order, so the counter word of a derivation is a shuffle of the counter words of its subtrees, and a dynamic program over subwords has no control over the counters; this is the obstacle that the Earley-style algorithms of \citet{nishida2012tcs,nishida2012la} for Petri net controlled grammars without erasing and cyclic rules have to address. Under leftmost derivations, by Lemma~\ref{lem:decomp}, the counter word of a derivation is the concatenation of the counter word of its first rule with the counter words of the subtrees in their left-to-right order, so the counters can be threaded through a table of subwords. In this section we show that, for grammars without erasing and cyclic rules, membership is solvable in polynomial time for every fixed number of counters, that it is NP-complete when the number of counters is part of the input, already for right-linear grammars, and that erasing rules make membership exactly as hard as emptiness.

Recall from Section~\ref{sec:prelim} that a grammar is $\lambda$-free if it has no erasing rule and cycle-free if there is no nonterminal $A$ with $A\der{}^{+}A$; for $\lambda$-free grammars, cycle-freeness means that the graph of unit rules $A\rightarrow B$ with $B\in V$ is acyclic. In the \emph{membership problem} for leftmost $k$-PNCGs, the $k$-PNCG $(G,N_k)$ and the word $w$ are both part of the input, and we ask whether $w\in\Llm(G,N_k)$; when $k$ is not fixed, it is part of the input as well.

\subsection{Short derivations and a normal form}

\begin{lemma}\label{lem:length}
Let $G=(V,\Sigma,S,R)$ be $\lambda$-free and cycle-free, and let $w\in\Sigma^n$ with $n\geq1$. Every derivation $S\der{\pi}w$ satisfies $|\pi|\leq(2n-1)|V|$.
\end{lemma}

\begin{proof}
The internal nodes of the derivation tree are the rule applications, and the $n$ leaves are the letters of $w$, since $G$ is $\lambda$-free. Counting edges in two ways shows that the sum of (number of children $-1$) over the internal nodes is $n-1$, so at most $n-1$ internal nodes have two or more children, and at most $n$ internal nodes have a single child that is a leaf. Every other internal node applies a unit rule $A\rightarrow B$. Starting from a unit node and descending through unit nodes we reach a node of one of the first two kinds, and the unit nodes above a fixed such node form a chain whose labels, together with the label of the node itself, are pairwise distinct, since a repetition would give $A\der{}^{+}A$. Hence every node of the first two kinds carries at most $|V|-1$ unit nodes above it, and the tree has at most $(2n-1)|V|$ internal nodes.
\end{proof}

\begin{lemma}\label{lem:binary}
For every $k$-PNCG $(G,N_k)$ one can construct in linear time a $k$-PNCG $(G',N'_k)$ whose rules have right sides of length at most two, such that $\Llm(G',N'_k)=\Llm(G,N_k)$, and such that $G'$ is $\lambda$-free, respectively cycle-free, whenever $G$ is.
\end{lemma}

\begin{proof}
Every rule $r: A\rightarrow X_1X_2\cdots X_m$ with $m\geq3$ and $X_l\in V\cup\Sigma$ is replaced by the rules
\[
r_1: A\rightarrow X_1\langle r,2\rangle,\quad r_l: \langle r,l\rangle\rightarrow X_l\langle r,l+1\rangle\ (2\leq l\leq m-2),\quad r_{m-1}: \langle r,m-1\rangle\rightarrow X_{m-1}X_m,
\]
with new nonterminals $\langle r,l\rangle$, and the transition of $r_1$ receives the counter arcs of the transition of $r$, while the transitions of the other new rules receive none; the sets of Definition~\ref{def:kPN} for $N'_k$ are obtained from those of $N_k$ by this renaming, so their conditions are preserved. The new nonterminals have exactly one rule each, which is neither erasing nor a unit rule, so $\lambda$-freeness and cycle-freeness are preserved. Each derivation tree of $G'$ arises from a derivation tree of $G$ by replacing every node of a long rule $r$ with a right comb of $m-1$ nodes, and conversely. By Lemma~\ref{lem:decomp}, a leftmost derivation applies the comb in the order $r_1$, the subtree of $X_1$, $r_2$, the subtree of $X_2$, and so on, so its counter word is $\eta(r)$ followed by the counter words of the subtrees of $X_1,\ldots,X_m$ in this order, which is the counter word of the corresponding leftmost derivation of $G$. Lemma~\ref{lem:counters} then gives $\Llm(G',N'_k)=\Llm(G,N_k)$.
\end{proof}

\subsection{A polynomial algorithm for every fixed number of counters}

\begin{theorem}\label{thm:membership-fixed}
Let $k\geq1$ be fixed. The membership problem for leftmost $k$-PNCGs without erasing and cyclic rules is decidable in polynomial time; for a grammar of size $g$ and a word of length $n$, the running time is $O(g^{3k+1}n^{3k+3})$, where operations on counter values, which have $O(\log(gn))$ bits, are counted at unit cost.
\end{theorem}

\begin{proof}
By Lemma~\ref{lem:binary} we may assume that every rule has the form $A\rightarrow X$ or $A\rightarrow XY$ with $X,Y\in V\cup\Sigma$, the grammar remaining $\lambda$-free and cycle-free and its size $O(g)$. Let $w=a_1\cdots a_n$ and, using Lemma~\ref{lem:length} for the transformed grammar, let $M=(2n-1)|V|$; every derivation of $w$ has at most $M$ steps, every step changes every counter by at most one, and therefore every counter value along an accepted derivation of $w$ lies in $\{0,\ldots,M\}$. Let $B=\{0,\ldots,M\}^k$. For $X\in V\cup\Sigma$, $0\leq i<j\leq n$ and $c,d\in B$, let $\mathcal{T}(X,i,j,c,d)$ state that there is a leftmost derivation $X\lmder{\pi}a_{i+1}\cdots a_j$ with $\run{c}{\eta(\pi)}{d}$ and all intermediate values in $B$; for a terminal $X$ this means $j=i+1$, $X=a_j$, $\pi=\lambda$ and $c=d$. By Lemma~\ref{lem:decomp}, for a nonterminal $A$ the statement $\mathcal{T}(A,i,j,c,d)$ holds if and only if there is a rule $r$ for $A$ and a vector $c'\in B$ with $\run{c}{\eta(r)}{c'}$ such that either $r: A\rightarrow X$ and $\mathcal{T}(X,i,j,c',d)$, or $r: A\rightarrow XY$ and $\mathcal{T}(X,i,h,c',e)$ and $\mathcal{T}(Y,h,j,e,d)$ for some $i<h<j$ and $e\in B$. We evaluate these statements in order of increasing $j-i$. Within a fixed span, a statement for $A$ depends on statements for the same span only through unit rules $A\rightarrow B$ with $B\in V$, because binary rules split a span into two nonempty parts in a $\lambda$-free grammar, and since the graph of unit rules is acyclic we may evaluate the nonterminals of a span in reverse topological order of this graph. Finally, $w\in\Llm(G,N_k)$ if and only if $\mathcal{T}(S,0,n,0,0)$, by Lemma~\ref{lem:counters}.

For a fixed entry $(A,i,j,c,d)$, the vector $c'$ is determined by $c$ and $r$, and a binary rule requires a loop over $h$ and $e$, so the entry costs $O(|R_A|\,n\,|B|)$, where $R_A$ is the set of rules for $A$. Summing over the $n^2|B|^2$ choices of $(i,j,c,d)$ and over $A$ gives $O(|R|\,n^3|B|^3)$. Since $M\leq2ng$, we have $|B|=(M+1)^k=O((gn)^k)$, and the total time is $O(g\cdot n^3\cdot(gn)^{3k})=O(g^{3k+1}n^{3k+3})$.
\end{proof}

\subsection{An unbounded number of counters}

\begin{theorem}\label{thm:membership-np}
The membership problem for leftmost Petri net controlled grammars without erasing and cyclic rules, with the number of counters part of the input, is NP-complete. It is NP-hard already for right-linear grammars and words over a one-letter alphabet.
\end{theorem}

\begin{proof}
\emph{Membership in NP.} By Lemma~\ref{lem:length}, a leftmost derivation of $w$ has at most $(2n-1)|V|$ steps, and its counter values have polynomially many bits, so a nondeterministic algorithm guesses the derivation and checks it, together with the counter run, in polynomial time.

\emph{NP-hardness.} We reduce satisfiability of formulas in conjunctive normal form with at most three literals per clause. Let $\varphi$ have the variables $x_1,\ldots,x_p$ and the nonempty clauses $C_1,\ldots,C_q$, each a set of literals. We use one counter $q_j$ per clause, so $k=q$, and the alphabet $\{a\}$. For every variable $x_i$ and every truth value $b\in\{\mathrm{T},\mathrm{F}\}$, let $j_1,\ldots,j_s$ be the clauses satisfied by setting $x_i$ to $b$, that is, the clauses containing $x_i$ if $b=\mathrm{T}$ and $\neg x_i$ if $b=\mathrm{F}$. The grammar has the rules
\[
X_i\rightarrow V^{b}_{i,0},\qquad V^{b}_{i,l-1}\rightarrow V^{b}_{i,l}\ (1\leq l\leq s),\qquad V^{b}_{i,s}\rightarrow a\,X_{i+1},
\]
where the rule $V^{b}_{i,l-1}\rightarrow V^{b}_{i,l}$ increments $q_{j_l}$. For every clause $C_j$ and every $1\leq t\leq|C_j|$ it has the rules
\[
Y_j\rightarrow D_{j,t,0},\qquad D_{j,t,l-1}\rightarrow D_{j,t,l}\ (1\leq l\leq t-1),\qquad D_{j,t,t-1}\rightarrow a\,Y_{j+1},
\]
together with $X_{p+1}\rightarrow Y_1$ and $Y_{q+1}\rightarrow a$,
where the rules $D_{j,t,l-1}\rightarrow D_{j,t,l}$ and $D_{j,t,t-1}\rightarrow a\,Y_{j+1}$ decrement $q_j$, so that the block for $(j,t)$ decrements $q_j$ exactly $t$ times. The start symbol is $X_1$, and $w=a^{p+q+1}$. The grammar is right-linear, $\lambda$-free and cycle-free, every transition is connected with at most one counter, and every counter has an input and an output transition, so the net is a $q$-Petri net in the sense of Definition~\ref{def:kPN}; its size is polynomial in the size of $\varphi$.

Every derivation from $X_1$ is leftmost, consists of a choice $b_i$ for every variable followed by a choice $t_j$ for every clause, and generates $w$. Let $c_j$ be the number of literals of $C_j$ that are true under the assignment $(b_1,\ldots,b_p)$. The variable phase performs only increments, and after it the counter $q_j$ holds exactly $c_j$, since every true literal of $C_j$ contributes one increment and no other rule of this phase touches $q_j$. The clause phase performs only decrements, and the block chosen for clause $j$ decrements $q_j$ exactly $t_j$ times; this is possible, with the counter staying nonnegative, if and only if $t_j\leq c_j$, and it leaves $q_j$ at zero if and only if $t_j=c_j$. Hence the derivation reaches the final marking if and only if $t_j=c_j$ for every clause, and since $t_j$ ranges over $\{1,\ldots,|C_j|\}$ and $c_j\leq|C_j|$, a choice of the numbers $t_j$ for which the derivation is accepted exists if and only if $c_j\geq1$ for every $j$, that is, if and only if the assignment satisfies $\varphi$. Therefore $w\in\Llm(G,N_q)$ if and only if $\varphi$ is satisfiable.
\end{proof}

Since every derivation of a right-linear grammar is leftmost, the same reduction shows that membership is NP-hard also for unrestricted $k$-PNCGs without erasing and cyclic rules when $k$ is part of the input. The first part of the proof applies to unrestricted derivations without change, because Lemma~\ref{lem:length} bounds every derivation of $w$, so this problem is NP-complete as well. Theorems~\ref{thm:membership-fixed} and~\ref{thm:membership-np} together locate the source of hardness of leftmost membership: it is the number of counters, not the grammar.

\subsection{Erasing rules}

\begin{theorem}\label{thm:membership-erasing}
For every $k\geq1$, the membership problem for leftmost $k$-PNCGs with erasing rules and the emptiness problem for leftmost $k$-PNCGs are polynomial-time interreducible, and the reductions preserve $k$.
\end{theorem}

\begin{proof}
\emph{From emptiness to membership.} Let $(G,N_k)$ be given and let $G^{\lambda}$ arise from $G$ by deleting all terminals from the right sides of the rules, the labels and the net being unchanged. The positions of terminals do not affect which nonterminal is leftmost, so the leftmost derivations of $G$ and of $G^{\lambda}$ are the same rule sequences, and $\lambda\in\Llm(G^{\lambda},N_k)$ if and only if $\Llm(G,N_k)\neq\emptyset$.

\emph{From membership to emptiness.} Let $(G,N_k)$ and $w=a_1\cdots a_n$ be given; by Lemma~\ref{lem:binary} we may assume that every rule has the form $A\rightarrow\lambda$, $A\rightarrow X$ or $A\rightarrow XY$. We use the construction of \citet{barhillel1961} for the intersection with the one-word language $\{w\}$. For $X\in V\cup\Sigma$ and $0\leq i\leq j\leq n$, let $\llbracket i,X,j\rrbracket$ be a new nonterminal $[i,X,j]$ if $X\in V$, the terminal $a_j$ if $X=a_j$ and $j=i+1$, and undefined otherwise. The grammar $G_w$ has the start symbol $[0,S,n]$ and, for every rule $r$ of $G$ and all indices for which the right side is defined, the rules
\begin{align*}
&[i,A,i]\rightarrow\lambda && \text{for } r: A\rightarrow\lambda,\\
&[i,A,j]\rightarrow\llbracket i,X,j\rrbracket && \text{for } r: A\rightarrow X,\\
&[i,A,j]\rightarrow\llbracket i,X,h\rrbracket\,\llbracket h,Y,j\rrbracket && \text{for } r: A\rightarrow XY \text{ and } i\leq h\leq j,
\end{align*}
each with its own label, called a \emph{copy} of $r$, and its transition receives the counter arcs of the transition of $r$. The sets of Definition~\ref{def:kPN} for the new net $N^w_k$ consist of the copies of the transitions in the original sets, which preserves the disjointness conditions. Since a rule may have no copy at all, a set $T^i_1$ could become empty while $T^i_2$ does not; to exclude this, we add for every counter an unreachable nonterminal $Z_i$ with the rules $Z_i\rightarrow Z'_i$, which increments $q_i$, and $Z'_i\rightarrow\lambda$, which decrements it; unreachable rules do not affect the language. By induction on derivations, using Lemma~\ref{lem:decomp}, the leftmost derivations of terminal words from $[i,A,j]$ in $G_w$ are exactly the liftings of the leftmost derivations $A\lmder{\pi}a_{i+1}\cdots a_j$ of $G$, with the same tree up to indices, so a leftmost derivation of $G_w$ and its projection to $G$ have the same counter word. By Lemma~\ref{lem:counters}, $\Llm(G_w,N^w_k)\neq\emptyset$ if and only if $w\in\Llm(G,N_k)$. The grammar $G_w$ has $O(|R|\,(n+1)^3+k)$ rules, a bound that remains valid for $w=\lambda$.
\end{proof}

\begin{corollary}\label{cor:membership-erasing}
Membership for leftmost $k$-PNCGs with erasing rules is decidable for every $k$. Already the question whether $\lambda\in\Llm(G,N_k)$ is Ackermann-hard when $k$ is part of the input, and it is $\mathcal{F}_d$-hard for leftmost $(\lfloor d/2\rfloor+6)$-PNCGs for every $d\geq3$.
\end{corollary}

\begin{proof}
Decidability follows from Theorem~\ref{thm:membership-erasing} and Corollary~\ref{cor:decidable}. The lower bounds follow from Corollary~\ref{cor:lower} through the first reduction of Theorem~\ref{thm:membership-erasing}, which asks only for the membership of $\lambda$ and preserves the number of counters.
\end{proof}

\begin{remark}\label{rem:membership-open}
Two cases lie between Theorems~\ref{thm:membership-fixed} and~\ref{thm:membership-erasing}. For grammars without erasing rules but with cycles of unit rules, derivations of a fixed word may be arbitrarily long, and the counters are no longer bounded by $|w|$; Proposition~\ref{prop:unit-cycles} in Section~\ref{sec:table} shows that membership is then Ackermann-complete when $k$ is part of the input, in both modes, but remains strictly easier than leftmost emptiness for every fixed $k\geq12$. For unrestricted derivations, a fixed number of additional places and grammars without erasing and cyclic rules, the complexity of membership is open, since the interleaving of subtrees defeats the table of Theorem~\ref{thm:membership-fixed} (see Section~\ref{sec:conclusion}).
\end{remark}

\section{The complexity landscape}\label{sec:table}

We now set the leftmost mode against the unrestricted mode of \citet{dassow2008kpn,dassow2010bounded}. For the unrestricted mode, the emptiness of $L(G,N_k)$ is, by Definition~\ref{def:kPN} and Proposition~\ref{prop:cfPN}, the reachability problem for the net $N_k$ from $\mu_0$ to $\tau$, a Petri net with $|V|+k$ places, equivalently a vector addition system with states of dimension $|V|+k$; the upper bounds therefore come from vector addition systems directly, whereas the lower bounds have to be transported into $k$-Petri nets, whose structure is far more restricted than that of an arbitrary net. The following lemma does this through right-linear grammars, in which every derivation is leftmost, so that the two modes coincide. Table~\ref{tab:landscape} collects the results of the comparison together with those of Sections~\ref{sec:consequences} and~\ref{sec:membership}.

\begin{table}[!hb]
\centering
\small
\renewcommand{\arraystretch}{1.25}
\begin{tabular}{@{}>{\raggedright\arraybackslash}p{3.6cm}>{\raggedright\arraybackslash}p{5.5cm}>{\raggedright\arraybackslash}p{5.3cm}@{}}
\toprule
Problem & Leftmost derivations & Unrestricted derivations\\
\midrule
Emptiness, $k=1$ & decidable \citep{biziere2025}; PSPACE-hard; elementary if and only if thin $1$-GVAS reachability is elementary \citep{biziere2025}; in $\mathcal{F}_{2K}$ for thin grammars with $K_G\leq K$ (Prop.~\ref{prop:finite-index}, \cite{xue2026}) & decidable (Cor.~\ref{cor:unrestricted-emptiness}); NP-hard (Prop.~\ref{prop:np-one})\\
Emptiness, fixed $k$ & decidable, hyper-Ackermannian algorithm \citep{guttenberg2026}; $\mathcal{F}_{2k-11}$-hard for $k\geq7$ (Cor.~\ref{cor:lower}) & in Ackermann, in $\mathcal{F}_{\max(|V|+k,3)}$ for fixed $|V|$; $\mathcal{F}_{\lfloor(k-3)/2\rfloor}$-hard for $k\geq9$ (Cor.~\ref{cor:unrestricted-emptiness})\\
Emptiness, $k$ in the input & Ackermann-hard; hyper-Ackermannian algorithm & Ackermann-complete\\
Membership, no erasing or cyclic rules, fixed $k$ & polynomial time, $O(g^{3k+1}n^{3k+3})$ (Thm.~\ref{thm:membership-fixed}) & in NP (Prop.~\ref{prop:unrestricted-membership}); polynomial algorithm for fixed $k$ open; polynomial in $|w|$ for a subclass with the grammar fixed \citep{nishida2012la}\\
Membership, no erasing or cyclic rules, $k$ in the input & NP-complete, already for right-linear grammars and one letter (Thm.~\ref{thm:membership-np}) & NP-complete (Prop.~\ref{prop:unrestricted-membership})\\
Membership, no erasing rules, unit cycles allowed & in $\mathcal{F}_{\max(k,3)}$; Ackermann-complete for $k$ in the input; $\mathcal{F}_{\lfloor(k-3)/2\rfloor}$-hard for $k\geq9$ (Prop.~\ref{prop:unit-cycles}) & the same (Prop.~\ref{prop:unit-cycles})\\
Membership with erasing rules & equivalent to leftmost emptiness (Thm.~\ref{thm:membership-erasing}) & equivalent to unrestricted emptiness (Prop.~\ref{prop:unrestricted-membership})\\
\bottomrule
\end{tabular}
\caption{Complexity of emptiness and membership for $k$-Petri net controlled grammars in the leftmost and the unrestricted mode. Here $k$ is the number of places, fixed or part of the input as stated in the first column, $g$ is the size of the grammar and $n$ the length of the word; the rows for membership without erasing or cyclic rules concern $\lambda$-free, cycle-free grammars. All lower bounds hold for grammars without erasing rules, except those for membership with erasing rules. In the leftmost column, the PSPACE lower bound for $k=1$ carries over to every $k\geq1$.}
\label{tab:landscape}
\end{table}

\subsection{Vector addition systems inside right-linear grammars}

\begin{lemma}\label{lem:vass-rl}
For every $d$-VASS $\mathcal{V}=(Q,\Delta)$ and configurations $(p,s)$ and $(q,t)$, one can construct in exponential time a right-linear, $\lambda$-free and cycle-free $d$-PNCG $(G,N_d)$ such that $L(G,N_d)=\Llm(G,N_d)$, and this language is nonempty if and only if $(q,t)$ is reachable from $(p,s)$ in $\mathcal{V}$. If the vectors of $\mathcal{V}$ and the vectors $s,t$ are encoded in unary, the construction runs in polynomial time.
\end{lemma}

\begin{proof}
For a nonterminal $Y$, a word $u=u_1\cdots u_m\in\U^*$ and a symbol $Z$ that is a nonterminal or empty, a \emph{chain} from $Y$ to $bZ$ for $u$ consists of fresh nonterminals $C_1,\ldots,C_{m+1}$ and the rules $Y\rightarrow C_1$, $C_l\rightarrow C_{l+1}$ for $1\leq l\leq m$, the latter incrementing or decrementing the counter indicated by $u_l$, and $C_{m+1}\rightarrow bZ$; every derivation from $Y$ through the chain derives $bZ$ with counter word $u$. The grammar $G$ has a nonterminal $X_r$ for every state $r\in Q$, a start symbol $S'$, a chain from $S'$ to $bX_p$ for $e_1^{s_1}\cdots e_d^{s_d}$, a chain from $X_r$ to $bX_{r'}$ for $\nu(v)$ for every transition $(r,\mathrm{nop},v,r')\in\Delta$, and a chain from $X_q$ to $b$ for $(-e_1)^{t_1}\cdots(-e_d)^{t_d}$. To meet the condition $T^i_1\neq\emptyset\Leftrightarrow T^i_2\neq\emptyset$ of Definition~\ref{def:kPN}, we add, as in the proof of Theorem~\ref{thm:membership-erasing}, for every counter an unreachable nonterminal $Z_i$ with the rules $Z_i\rightarrow Z'_i$, which increments $q_i$, and $Z'_i\rightarrow b$, which decrements it. Every rule is connected with at most one counter, so $N_d$ is a $d$-Petri net. The grammar is right-linear, $\lambda$-free and cycle-free, since the chains are fresh and end with a rule that emits $b$, and every sentential form contains at most one nonterminal, so every derivation is leftmost and $L(G,N_d)=\Llm(G,N_d)$. A terminal derivation from $S'$ passes through the states of a path $p=r_0,r_1,\ldots,r_n=q$ of $\mathcal{V}$ with transition vectors $v_1,\ldots,v_n$ and has the counter word $x\,\nu(v_1)\cdots\nu(v_n)\,y$, where $x$ consists of $s_i$ increments of each counter $i$ and $y$ of $t_i$ decrements. As in the proof of Lemma~\ref{lem:zero}, $\run{0}{x\,u\,y}{0}$ holds if and only if $\run{s}{u}{t}$, and by Lemma~\ref{lem:unit} the latter holds for $u=\nu(v_1)\cdots\nu(v_n)$ if and only if the path is a run of $\mathcal{V}$ from $(p,s)$ to $(q,t)$. Lemma~\ref{lem:counters} completes the proof. The size of $G$ is linear in $|\Delta|$ times the largest norm of a vector, plus the norms of $s$ and $t$, which is exponential in a binary encoding and polynomial in a unary one.
\end{proof}

\begin{figure}[!hb]
\centering
\includegraphics{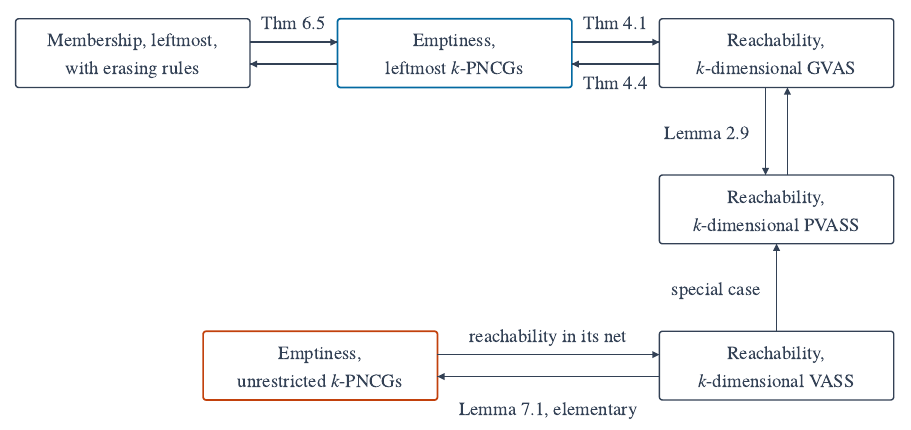}
\caption{Reductions between the decision problems of the paper. An arrow from one problem to another means that the first reduces to the second, in polynomial time unless marked elementary, and a pair of opposite arrows marks interreducibility. Every arrow preserves the number $k$ of counters, except the one labeled ``reachability in its net'', which leads to a VASS of dimension $|V|+k$. Leftmost emptiness is outlined in blue and unrestricted emptiness in terracotta.}
\label{fig:reductions}
\end{figure}

Unlike the backward reduction of Theorem~\ref{thm:backward}, the lemma cannot use the doubling gadget $[u]_j\rightarrow[u]_{j-1}[u]_{j-1}$, since under unrestricted derivations the rewriting of a gadget may be postponed, and a postponed block of decrements would let later increments come first. The exponential cost of unary chains does no harm to the lower bounds we need, because for $k\geq3$ the class $\mathcal{F}_k$ is closed under elementary reductions and the class of Ackermannian problems under primitive-recursive ones \citep{schmitz2016}. The lemma completes the set of reductions on which our results rest, and Figure~\ref{fig:reductions} maps all of them.

\begin{corollary}\label{cor:unrestricted-emptiness}
For the unrestricted mode, the emptiness problem for $k$-PNCGs without erasing rules is
\begin{enumerate}[label=(\roman*),leftmargin=*]
\item decidable for every $k$, within Ackermannian time, and in $\mathcal{F}_{\max(|V|+k,3)}$ for grammars with a fixed number $|V|$ of nonterminals;
\item Ackermann-complete when $k$ is part of the input;
\item $\mathcal{F}_d$-hard for every fixed $k\geq9$, where $d=\lfloor(k-3)/2\rfloor$.
\end{enumerate}
\end{corollary}

\begin{proof}
(i) The net $N_k$ has $|V|+k$ places and size polynomial in the size of $G$. Splitting every transition $t$ into a step that subtracts $\varphi(\cdot,t)$ and a step that adds $\varphi(t,\cdot)$, through a state reserved for $t$, turns a Petri net with $m$ places into a vector addition system with states of dimension $m$ with the same reachability relation between markings; this detour through states is needed because the context-free Petri net has a self-loop on the place of $A$ for every rule $A\rightarrow\alpha$ in which $A$ occurs on the right side, and such a transition is not a plain vector addition. Reachability for vector addition systems with states is in Ackermann \citep{leroux2019} and in $\mathcal{F}_{m}$ for fixed dimension $m\geq3$ \citep{fu2024}, which gives the bound for fixed $|V|$ and $k$. (ii) The upper bound is (i); for the lower bound, VASS reachability is Ackermann-hard \citep{czerwinski2021ack,leroux2021}, and Lemma~\ref{lem:vass-rl} is an elementary reduction to unrestricted emptiness. (iii) Reachability for $(2d+3)$-VASS is $\mathcal{F}_d$-hard for $d\geq3$ (Theorem~1 in \cite{czerwinski2023}); adding unused counters, each with an unreachable pair of rules as in Lemma~\ref{lem:vass-rl}, we may assume $2d+3\leq k$, and Lemma~\ref{lem:vass-rl} is an elementary reduction that preserves the dimension.
\end{proof}

\begin{proposition}\label{prop:unrestricted-membership}
For every $k\geq1$, the membership problem for unrestricted $k$-PNCGs with erasing rules and the emptiness problem for unrestricted $k$-PNCGs are polynomial-time interreducible, and the reductions preserve $k$. For grammars without erasing and cyclic rules, membership for unrestricted $k$-PNCGs is in NP for every $k$, and NP-complete when $k$ is part of the input.
\end{proposition}

\begin{proof}
The constructions in the proof of Theorem~\ref{thm:membership-erasing}, together with the normal form of Lemma~\ref{lem:binary}, preserve derivation trees, and in each of them a derivation of the constructed grammar can be projected onto a derivation of the original grammar that applies the rules carrying counter arcs in the same relative order, and conversely; in the normal form, only the first rule of a comb carries counter arcs, and it precedes all descendants of the comb in every derivation. Hence the counter words of the two derivations coincide, and Lemma~\ref{lem:counters}, which holds for arbitrary derivations, gives the first statement. The second statement is the remark following Theorem~\ref{thm:membership-np}.
\end{proof}

\begin{proposition}\label{prop:np-one}
Emptiness for unrestricted $1$-PNCGs without erasing rules is NP-hard.
\end{proposition}

\begin{proof}
We reduce the subset sum problem. Given positive integers $a_1,\ldots,a_n$ and $T$, in binary, let $G$ have the rules $S\rightarrow A_1\cdots A_nD$, $A_i\rightarrow[e_1]^{(a_i)}$ and $A_i\rightarrow b$ for $1\leq i\leq n$, and $D\rightarrow[-e_1]^{(T)}$, together with the doubling gadgets and leaf rules $\ell_{\pm e_1}: [\pm e_1]_0\rightarrow b$ of the proof of Theorem~\ref{thm:backward}, and let $T^1_1=\{\gamma^{-1}(\ell_{e_1})\}$ and $T^1_2=\{\gamma^{-1}(\ell_{-e_1})\}$. A terminal derivation chooses a set $I$ of indices, applies $\sum_{i\in I}a_i$ increment leaves and $T$ decrement leaves, and nothing else changes the counter, so the final marking can be reached only if $\sum_{i\in I}a_i=T$; conversely, if this holds, the derivation that rewrites all increment leaves before the decrement leaves is accepted, since the order of rewriting is free in the unrestricted mode. The grammar is $\lambda$-free and of polynomial size.
\end{proof}

\begin{proposition}\label{prop:unit-cycles}
For grammars without erasing rules in which cycles of unit rules are allowed, membership for $k$-PNCGs, in the leftmost as well as in the unrestricted mode,
\begin{enumerate}[label=(\roman*),leftmargin=*]
\item is decidable in $\mathcal{F}_{\max(k,3)}$ for every fixed $k$;
\item is Ackermann-complete when $k$ is part of the input;
\item is $\mathcal{F}_{\lfloor(k-3)/2\rfloor}$-hard for every fixed $k\geq9$,
\end{enumerate}
and the lower bounds hold already for right-linear grammars and the one-letter word $b$.
\end{proposition}

\begin{proof}
For the upper bounds, let $w$ have length $n\geq1$. In the leftmost mode we use the top-down parser with counters that is described in the proof of Theorem~\ref{thm:automata}: since the grammar is $\lambda$-free, every symbol on its stack derives at least one letter of the unread input, so along every accepting computation the stack holds at most $n+1$ symbols, and we discard the branches in which it grows beyond this bound. The triples of a state, a stack content of length at most $n+1$ and an input position then form the control states of a $k$-VASS whose transitions perform the unit counter steps of the parser, and $w$ is accepted if and only if a final control state is reachable from the initial one with the counters going from $0$ to $0$. In the unrestricted mode we take as control states the sentential forms of length at most $n$, which suffice because every symbol of a sentential form derives at least one letter of $w$, and as transitions the applications of a rule at an occurrence of its left side, with the counter word of the rule; $w$ belongs to the language if and only if $(w,0)$ is reachable from $(S,0)$. In both cases the $k$-VASS has exponentially many states, so these are elementary reductions to reachability for $k$-VASS, which is in $\mathcal{F}_k$ \citep{fu2024} and in Ackermann when $k$ is part of the input \citep{leroux2019}; this gives (i) and the upper bound of (ii), since $\mathcal{F}_{\max(k,3)}$ is closed under elementary reductions \citep{schmitz2016}.

For the lower bounds we modify Lemma~\ref{lem:vass-rl}: every chain that ends with the rule $C_{m+1}\rightarrow bX_{r'}$ now ends with the unit rule $C_{m+1}\rightarrow X_{r'}$, including the chain from $S'$, while the final chain from $X_q$ still ends with $C_{m+1}\rightarrow b$. The grammar remains right-linear and $\lambda$-free, it now has cycles of unit rules whenever $\mathcal{V}$ has cycles, it generates at most the word $b$, and every derivation is leftmost; by the proof of Lemma~\ref{lem:vass-rl}, $b$ belongs to its language if and only if $(q,t)$ is reachable from $(p,s)$. This is an elementary reduction from VASS reachability with the dimension preserved, and the lower bounds follow as in Corollary~\ref{cor:unrestricted-emptiness}.
\end{proof}

In the leftmost mode, membership with cycles of unit rules is therefore strictly easier than emptiness for every fixed $k\geq12$: emptiness is $\mathcal{F}_{2k-11}$-hard by Corollary~\ref{cor:lower}, membership lies in $\mathcal{F}_k$, and $2k-11>k$, so the strictness of the fast-growing hierarchy separates the two problems. With $k$ part of the input, membership with cycles of unit rules is Ackermann-complete in both modes, whereas leftmost emptiness is only known to lie between Ackermann and the hyper-Ackermannian algorithm of \citet{guttenberg2026}.

\subsection{The table}

Two features of Table~\ref{tab:landscape} and Figure~\ref{fig:reductions} stand out. For membership of grammars without erasing and cyclic rules, the leftmost mode admits a polynomial algorithm for every fixed number of counters, whereas for the unrestricted mode only membership in NP is known, the obstacle being the interleaving of subtrees rather than the counters, and whether unrestricted membership is polynomial for a fixed number of counters remains open; when the number of counters is part of the input, both modes are NP-complete, and with erasing rules membership is as hard as emptiness in each mode. For emptiness, with the number of counters part of the input, the leftmost mode is at least as hard as the unrestricted one: unrestricted emptiness is the reachability problem for the net $N_k$, which reduces in polynomial time to leftmost emptiness through the inclusion of VASS in PVASS, Lemma~\ref{lem:pvass} and Theorem~\ref{thm:backward}, although with $|V|+k$ counters instead of $k$. For a fixed number of counters, the two columns can so far be compared only through their lower bounds, which in the leftmost column come from pushdown vector addition systems and are stronger than those for VASS.

The PSPACE lower bound in the first row of Table~\ref{tab:landscape} follows from the PSPACE-hardness of coverability for one-dimensional PVASS, which \citet{englert2021} prove even for acyclic systems, through Lemma~\ref{lem:pvass} and Theorem~\ref{thm:backward}; coverability of a target $(q,t)$ reduces to reachability of $(q',t)$ by a new state $q'$ reached from $q$ by $\mathrm{nop}$ and carrying a loop that decrements the counter and loops that pop every stack symbol, without changing the dimension, and this lower bound is also the one recorded by \citet{ganardi2022} for reachability; the bound $\mathcal{F}_{2k-11}$ in the second row is Corollary~\ref{cor:lower} rewritten for a fixed number $k$ of counters, since $\lfloor(2k-11)/2\rfloor+6=k$. The entries for membership with cycles of unit rules are those of Proposition~\ref{prop:unit-cycles}, and they coincide in the two modes because the lower bounds are obtained with right-linear grammars.

\FloatBarrier
\section{Generative power}\label{sec:power}

For a fixed grammar and net, $\Llm(G,N_k)\subseteq L(G,N_k)$, and Example~\ref{ex:orientation} shows that the inclusion can be strict in the strongest sense; at the level of families, however, the two modes are not ordered by this observation, since a leftmost language may be generated in the unrestricted mode only by a different grammar, if at all. The unrestricted families are well understood: Petri net controlled grammars with arbitrary nets and final markings are equivalent to matrix grammars without appearance checking \citep{dassow2009labeling,zetzsche2011erasing}, the families $\mathbf{PN}_k$ lie inside them and form an infinite hierarchy \citep{dassow2010bounded}, and in the algebraic view of \citet{zetzsche2011monoids} Petri net controlled grammars are context-free valence grammars over powers of the bicyclic monoid, the product of the monoid elements being taken in the order in which the rules are applied. In this view, the leftmost mode is the valence grammar whose product is taken in the order of a leftmost derivation, and the natural automaton counterpart of such a grammar is a pushdown automaton whose storage is extended by partially blind counters. We show that this counterpart is exact, with the number of counters preserved.

\subsection{An automaton characterization}

\begin{definition}\label{def:pbpda}
A \emph{pushdown automaton with $k$ partially blind counters} ($k$-PBPDA) is a construct $\mathcal{A}=(Q,\Sigma,\Gamma,\Delta,q_0,F)$, where $Q$, $\Gamma$ and $\mathit{Op}$ are as in Definition~\ref{def:PVASS}, $\Sigma$ is the input alphabet, $q_0\in Q$, $F\subseteq Q$, and $\Delta\subseteq Q\times(\Sigma\cup\{\lambda\})\times\mathit{Op}\times\Int^k\times Q$ is finite. A transition $(p,a,o,v,q)$ reads $a$ and acts on the configuration $(p,z,c)$ as the PVASS transition $(p,o,v,q)$ does, in particular only if $c+v\in\Nat^k$. The automaton \emph{accepts} $w$ if it reaches a configuration $(q_f,\lambda,0)$ with $q_f\in F$ from $(q_0,\lambda,0)$ while reading $w$, and $\mathcal{L}(k\text{-PBPDA})$ denotes the family of accepted languages.
\end{definition}

Without the stack, $k$-PBPDA are the partially blind $k$-counter automata of \citet{greibach1978}, whose languages, taken over all $k$, are the Petri net languages in the sense of \citet{hack1976}, that is, the languages of labeled nets with final markings and $\lambda$-labeled transitions admitted \citep{greibach1978,zetzsche2013silent}; with the stack, they are pushdown Petri nets read as acceptors, the systems whose numerical behavior \citet{leroux2019lmcs} study through grammar-controlled vector addition systems.

\begin{theorem}\label{thm:automata}
For every $k\geq1$, $\PNlml{k}=\mathcal{L}(k\text{-PBPDA})$.
\end{theorem}

\begin{proof}
\emph{Inclusion from left to right.} Let $(G,N_k)$ be a $k$-PNCG with $G=(V,\Sigma,S,R)$. The automaton $\mathcal{A}_G$ is the top-down parser of $G$ equipped with the counters of $N_k$. Its stack alphabet is $V\cup\Sigma\cup\{\#\}$. From $q_0$ it pushes $\#$ and then $S$ and enters a state $q$. In $q$, for every rule $r: A\rightarrow X_1\cdots X_m$, it may pop $A$ and push $X_m,\ldots,X_1$, so that $X_1$ is on top, while applying the letters of the counter word $\eta(r)$ in their order, the decrement before the increment; this uses at most $m+2$ transitions through intermediate states reserved for $r$, all reading $\lambda$. In $q$ it may also pop a terminal $a$ while reading $a$, and pop $\#$ while moving to the only final state $q_f$. In every configuration with state $q$ the stack, read from the top down to $\#$, is the unprocessed part of a sentential form of a leftmost derivation of $G$, whose processed part is the input read so far: the symbol on top is therefore the leftmost symbol not yet matched, and when it is a nonterminal it is the leftmost nonterminal of the sentential form. Hence the accepting computations on $w$ correspond to the leftmost derivations $S\lmder{\pi}w$, and along such a computation the counters perform exactly the counter word $\eta(\pi)$. The computation ends with zero counters if and only if $\run{0}{\eta(\pi)}{0}$, which by Lemma~\ref{lem:counters} means that the derivation is accepted by $N_k$.

\emph{Inclusion from right to left.} Let $\mathcal{A}=(Q,\Sigma,\Gamma,\Delta,q_0,F)$ be a $k$-PBPDA. As in the proof of Lemma~\ref{lem:pvass}, we use the triple construction, but now with the transitions themselves as terminals: the nonterminal $X_{p,q}$ has the productions $X_{p,p}\rightarrow\lambda$, $X_{p,q}\rightarrow\tau$ for $\tau=(p,a,\mathrm{nop},v,q)\in\Delta$, $X_{p,q}\rightarrow X_{p,r}X_{r,q}$, and $X_{p,q}\rightarrow\tau\,X_{p',q'}\,\tau'$ for a push transition $\tau$ from $p$ to $p'$ and a pop transition $\tau'$ from $q'$ to $q$ of the same stack symbol, and it generates exactly the balanced sequences of transitions from $p$ to $q$. The grammar $G$ arises from these productions by replacing every terminal $\tau=(p,a,o,v,q)$ by a nonterminal $\langle\tau\rangle$ with the single rule
\[
\langle\tau\rangle\rightarrow L_{u_1}\cdots L_{u_m}\,a,\qquad u_1\cdots u_m=\nu(v),
\]
where $a$ is the letter read by $\tau$ or empty; it has the start rules $S'\rightarrow X_{q_0,q_f}$ for $q_f\in F$ and, for every $u\in\U$, the erasing leaf rule $\ell_u: L_u\rightarrow\lambda$. The net $N_k$ connects only the leaf rules with counters, by $T^i_1=\{\gamma^{-1}(\ell_{e_i})\}$ and $T^i_2=\{\gamma^{-1}(\ell_{-e_i})\}$. Since $\langle\tau\rangle$ and $L_u$ have one rule each, the argument of statements (a) and (b) in the proof of Theorem~\ref{thm:backward} shows that the leftmost terminal derivations of $G$ from $X_{p,q}$ correspond to the balanced sequences $\tau_1\cdots\tau_n$ from $p$ to $q$, in such a way that the derivation generates $a_{\tau_1}\cdots a_{\tau_n}$ and has the counter word $\nu(v_{\tau_1})\cdots\nu(v_{\tau_n})$. A computation from $(q_0,\lambda,0)$ to $(q_f,\lambda,0)$ is a balanced sequence whose vector word is a run from $0$ to $0$, so by Lemma~\ref{lem:unit} and Lemma~\ref{lem:counters} the words accepted by $\mathcal{A}$ are exactly the words of $\Llm(G,N_k)$.
\end{proof}

In the valence framework, Theorem~\ref{thm:automata} is the leftmost instance of the correspondence between context-free valence grammars and valence pushdown automata studied by \citet{fernau2002} and \citet{zetzsche2011monoids}, here over the powers $\mathcal{B}^k$ of the bicyclic monoid; the point of the direct proof above is that it keeps the number $k$ of counters fixed in both directions and identifies the leftmost restriction as the one that makes the correspondence work for a noncommutative monoid.

\begin{corollary}\label{cor:closure}
For every $k\geq1$:
\begin{enumerate}[label=(\roman*),leftmargin=*]
\item $\PNlml{k}$ is a full trio closed under union, that is, it is closed under union, arbitrary morphisms, inverse morphisms and intersection with regular sets;
\item $\PNlml{k}$ contains the context-free languages and the languages of partially blind $k$-counter automata, so the union of the families $\PNlml{k}$ contains all Petri net languages;
\item if $L\in\PNlml{k}$ and $L'$ is accepted by a partially blind $l$-counter automaton, then $L\cap L'\in\PNlml{k+l}$;
\item emptiness and membership are decidable for $\PNlml{k}$.
\end{enumerate}
\end{corollary}

\begin{proof}
(i) and (iii) follow from Theorem~\ref{thm:automata} by the usual product constructions: a $k$-PBPDA is run in parallel with a finite transducer, or with a finite automaton, or with a partially blind $l$-counter automaton whose counters are added to its own, and union is realized by a new initial state. (ii) A context-free language is accepted by a $k$-PBPDA that never uses its counters, and a partially blind $k$-counter automaton is a $k$-PBPDA that never uses its stack; the statement on Petri net languages is the characterization of \citet{greibach1978}. (iv) is Corollary~\ref{cor:decidable} together with Theorem~\ref{thm:membership-erasing}.
\end{proof}

\subsection{Grammars without erasing rules}

\begin{proposition}\label{prop:lambda-free}
For every $k\geq1$:
\begin{enumerate}[label=(\roman*),leftmargin=*]
\item every context-free language without the empty word belongs to $\PNlm{1}$, and $\PNlm{k}\subseteq\PNlm{k+1}\subseteq\PNlml{k+1}$;
\item the language $\{a^nb^nc^n\mid n\geq1\}$ belongs to $\PNlm{1}$, so the context-free languages without the empty word are strictly contained in $\PNlm{1}$;
\item every language generated by a leftmost $k$-PNCG without erasing and cyclic rules is context-sensitive.
\end{enumerate}
\end{proposition}

\begin{proof}
(i) Definition~\ref{def:kPN} allows $T^i_1=T^i_2=\emptyset$, as already used by \citet{dassow2010bounded} for the inclusion of the context-free languages in $\mathbf{PN}_1$; with such a counter the net imposes no condition, and every word of $L(G)$ has a leftmost derivation, so $\Llm(G,N_1)=L(G)$ for a $\lambda$-free grammar $G$. The same device adds an unused counter, which gives $\PNlm{k}\subseteq\PNlm{k+1}$, and the last inclusion is trivial. (ii) is Example~\ref{ex:orientation}. (iii) Let $(G,N_k)$ be given and $|w|=n$. A nondeterministic machine simulates the automaton $\mathcal{A}_G$ of Theorem~\ref{thm:automata} on $w$. Since $G$ is $\lambda$-free, every symbol on the stack derives at least one letter of the unread input, so along every computation that accepts $w$ the stack holds at most $n+1$ symbols; by Lemma~\ref{lem:length}, every computation that accepts $w$ performs at most $(2n-1)|V|$ expansions, so the counters stay below this number and need $O(\log n)$ bits each. The machine rejects as soon as the stack would exceed $n+1$ symbols or the number of expansions would exceed $(2n-1)|V|$, so it works in linear space on every branch, and $\Llm(G,N_k)$ is context-sensitive.
\end{proof}

Proposition~\ref{prop:lambda-free}(iii) leaves out the grammars without erasing rules that have cycles of unit rules. Such cycles behave like silent transitions on the counters, since a cycle $A\der{}^{+}A$ of unit rules changes the counters without consuming input or changing the sentential form, and for partially blind counter automata silent transitions cannot be removed in general; \citet{zetzsche2013silent} shows, for automata with blind and partially blind counters, that they can be removed exactly when there is at most one partially blind counter. For membership, Proposition~\ref{prop:unit-cycles} shows that cycles of unit rules raise the complexity to that of VASS reachability. This suggests that the question whether cycles, or erasing rules, add generative power to leftmost Petri net controlled grammars is subtle, and it is the leftmost counterpart of the open question whether erasing rules add power to matrix grammars \citep{zetzsche2011erasing}.

\section{Conclusion}\label{sec:conclusion}

We have revisited Petri net controlled grammars from two directions that the original theory left aside, the complexity of their decision problems and the leftmost mode of derivation, and we have found that the two directions meet. Under leftmost derivations, the control of a context-free grammar by a $k$-Petri net is the same problem as reachability in a $k$-dimensional grammar-controlled vector addition system, and the identification preserves the number of counters in both directions. This places the recent decidability of reachability for pushdown vector addition systems, and the lower bounds that accompany it, directly into regulated rewriting: emptiness of leftmost $k$-Petri net controlled grammars is decidable for every $k$, it is Ackermann-hard when $k$ is part of the input, and it is $\mathcal{F}_k$-hard, for every $k\geq3$, already for $\lfloor k/2\rfloor+6$ places; both bounds hold for grammars without erasing rules.

The comparison with the unrestricted mode is perhaps the most instructive outcome. For membership of grammars without erasing and cyclic rules with a fixed number of places, the leftmost mode admits a polynomial algorithm, because the counter word of a leftmost derivation decomposes along the subtrees in their left-to-right order, whereas for the unrestricted mode we know only membership in NP, and a polynomial algorithm or a hardness result for fixed $k$ remains to be found; when the number of places is part of the input, both modes are NP-complete, already for right-linear grammars, so the hardness comes from the counters and not from the grammar. For emptiness, the order is reversed: with the number of places part of the input, the unrestricted mode is Ackermann-complete and reduces to the leftmost mode, which is Ackermann-hard and so far bounded from above only by a hyper-Ackermannian algorithm, and for a fixed number of places the leftmost mode carries the stronger lower bounds of pushdown vector addition systems. Cycles of unit rules mark the boundary of polynomial membership: with them, membership becomes as hard as VASS reachability in both modes, though it remains strictly easier than leftmost emptiness for every fixed $k\geq12$. The leftmost mode is therefore the parsing mode of Petri net controlled grammars, and the automaton characterization by pushdown automata with $k$ partially blind counters explains why: a leftmost derivation is exactly what a top-down parser with counters computes.

Several questions remain open, and the bridge theorem turns a number of them into questions about pushdown vector addition systems stated in the language of regulated rewriting. On the side of emptiness, it is not known whether the problem is elementary already for a single additional place; by Theorem~\ref{thm:bridge} and the reduction of \citet{biziere2025} to thin systems, this is the question whether reachability in thin one-dimensional GVAS is elementary, for which \citet{xue2026} have recently obtained an $\mathcal{F}_{2K}$ bound in terms of the index $K$. With the number of places part of the input, leftmost emptiness lies between Ackermann and the hyper-Ackermannian algorithm of \citet{guttenberg2026}, whose complexity they report to be conjectured optimal, and deciding which of the two bounds is tight is the same question for pushdown vector addition systems. For the unrestricted mode and a fixed number of places, we do not know whether emptiness is primitive-recursive uniformly in the grammar: the net of a $k$-Petri net controlled grammar has $|V|+k$ places, but its restriction to the places of the context-free Petri net is communication-free, and we expect that this structure makes its reachability problem considerably easier than that of an arbitrary net of the same dimension.

For membership, the case left open is the unrestricted mode with a fixed number of places and grammars without erasing and cyclic rules. The interleaving of subtrees defeats the table of Theorem~\ref{thm:membership-fixed}, and it is not clear whether the problem can be solved in polynomial time uniformly in the grammar or is NP-hard already for some fixed number of places; \citet{nishida2012la} gives an algorithm that is polynomial in the length of the word for a subclass of $k$-Petri net controlled grammars with the grammar fixed, which suggests that the answer depends on how the grammar enters the bound.

The generative power of the leftmost mode raises three further questions. The first is whether the hierarchy $\PNlml{1}\subseteq\PNlml{2}\subseteq\cdots$ is infinite. The languages $L_k=\{a_1^{n_1}b_1^{n_1}c_1^{n_1}\cdots a_{k}^{n_{k}}b_{k}^{n_{k}}c_{k}^{n_{k}}\mid n_1,\ldots,n_k\geq1\}$, of which $L_2$ appears as an example of a $2$-Petri net controlled grammar in \citet{dassow2010bounded}, are natural candidates for showing $L_{k+1}\notin\PNlml{k}$, but the pushdown store of a $k$-PBPDA may take over part of the counting, as it does for the factor $a^nb^n$ of each block. The second is how the leftmost families relate to the matrix languages, that is, whether every language generated by a matrix grammar without appearance checking, with erasing rules, belongs to some family $\PNlml{k}$, and whether, conversely, every language of $\bigcup_k\PNlml{k}$ is such a matrix language; by Theorem~\ref{thm:automata} and the characterization of \citet{dassow2009labeling} and \citet{zetzsche2011erasing}, this asks how the languages of pushdown automata with partially blind counters compare with the languages of Petri net controlled grammars in the unrestricted mode. The third is whether erasing rules add generative power, that is, whether $\PNlm{k}=\PNlml{k}$, up to the empty word, for some or all $k$, whether cycles of unit rules alone already provide the full power of erasing rules, and whether the languages of leftmost $k$-Petri net controlled grammars without erasing rules but with such cycles are still context-sensitive; it is in this form that the classical question of erasing rules in matrix grammars returns in the leftmost setting.

Lastly, the remaining families of Petri net controlled grammars, controlled by arbitrary nets with arbitrary labelings and final marking sets \citep{dassow2009labeling}, by special nets such as state machines, marked graphs and free-choice nets \citep{dassow2009special}, by place-labeled nets \citep{jan2017scienceasia}, or under concurrent firing \citep{mavlankulov2018kyb}, call for the same treatment. The forward reduction of the bridge theorem, which applies to every bijectively labeled net that extends the context-free Petri net (Remark~\ref{rem:general-nets}), is the natural starting point for it.

\section*{CRediT authorship contribution statement}

\textbf{Sherzod Turaev:} Conceptualization, Methodology, Formal analysis, Investigation, Visualization, Writing - original draft, Writing - review and editing. \textbf{Nor Haniza Sarmin:} Validation, Writing - review and editing. \textbf{Wan Heng Fong:} Validation, Writing - review and editing.

\section*{Declaration of competing interest}

The authors declare that they have no known competing financial interests or personal relationships that could have appeared to influence the work reported in this paper.

\section*{Funding}

This research did not receive any specific grant from funding agencies in the public, commercial, or not-for-profit sectors.

\section*{Data availability}

No data was used for the research described in the article.

\section*{Declaration of generative AI and AI-assisted technologies in the manuscript preparation process}

During the preparation of this work the authors used Claude (Anthropic) to assist with language editing and the refinement of draft passages, with the retrieval and verification of bibliographic records, and with the code that draws the figures. The mathematical results, their proofs, and the interpretation of the work are the authors' own. After using this tool, the authors reviewed and edited the content as needed and take full responsibility for the content of the published article.

\bibliographystyle{elsarticle-num-names}
\bibliography{refs_n02}

\end{document}